\documentclass[a4paper,11pt]{article}
\usepackage{pos}
\RequirePackage{booktabs, enumitem}
\RequirePackage{tikz}
 \usetikzlibrary{arrows}

\newcommand\be{\begin{equation}}
\newcommand\ee{\end{equation}}
\newcommand{\pa}{\partial}
\newcommand{\rd}{\mathrm{d}}
\newcommand{\K}{\mathbb{K}}
\newcommand{\Q}{\mathbb{P}}
\newcommand{\IL}{\mathbb{L}}
\newcommand{\tL}{\widetilde{L}}
\newcommand{\X}{\mathbb{X}}
\DeclareMathOperator{\Tr}{Tr}
\newcommand{\bra}[1]{\langle #1 |}
\newcommand{\ket}[1]{| #1 \rangle}

\def\GeV{\text{GeV}}
\def\MeV{\text{MeV}}
\def\keV{\text{keV}}
\def\eV{\text{eV}}
\def\sCH{{\scriptscriptstyle CH}}
\def\2#1{{\color{blue}#1}}
\newcommand{\cN}{\mathcal{N}}
\newcommand{\cX}{\mathcal{X}}
\def\xX{\xi_{\mathcal{X}}}
\def\define{\buildrel{\rm def}\over=}
\def\vev#1{\left\langle#1\right\rangle}

\title{Weighing the Quantum: Quantum Gravity,\\[-2pt]
 Quantum Spacetime and Gravitized Quantum Theory}
\ShortTitle{Quantum Gravity of Gravitized Quantum Space-Time-Matter}

\author[a]{Tristan H{\"u}bsch}
\author*[b]{Djordje Minic}

\affiliation[a]{Department of Physics that Astronomy, Howard University, Washington, DC, 20059, USA}

\affiliation[b]{Department of Physics, Virginia Tech, Blacksburg, VA 24061, USA}

\emailAdd{thubsch@howard.edu}
\emailAdd{dminic@vt.edu}

\abstract{Quantum theory is the reigning theory of matter in classical spacetime: there exists {\em\/no\/} conflict between quantum theory (including quantum field theory) and experiment. 
General relativity is the reigning theory of classical spacetime with (in principle quantum) matter sources: there is {\em\/no\/} conflict between general relativity and experiment.
However, spacetime physics is classical and background independent,
with fixed spacetime polarization and dynamical geometry of spacetime, 
while
quantum physics is intrinsically probabilistic and contextual, 
with a dynamical polarization and fixed geometry of the space of states that prescribes the fixed rule for computing probabilities --- the Born rule.
In other words, spacetime physics is classical, non-probabilistic, but background independent, generally covariant, and quantum physics is fundamentally probabilistic and contextual, but with the fixed Born rule, that violates the spirit of the principle of general covariance. We claim that {quantum gravity is ``gravitized quantum theory'' (which sheds light on the origin of quantum theory)}
{with a dynamical and contextual ``Born rule'' and intrinsic triple and higher order quantum interference, characterized by new cubic and hypercubic observables that take into account quantum correlations between prepared states, what is measured and back-reacted states},
and thus the elusive, logically consistent, coherent, comprehensive and cohesive union of quantum and spacetime dynamics 
(currently {\em\/not\/} implied by any experimental observation, except, perhaps, the cosmological constant and the masses and interactions of elementary particles), 
makes the state-space geometry and its intrinsic probability, dynamical and contextual, with 
paramount experimental tests of higher order interference of massive quantum probes underway.}

\FullConference{Bridging high and low energies in search of quantum gravity (BridgeQGschools)\\
June 2026\\
2$^{nd}$ BridgeQG Training School (Belgrade, Serbia)}

\tableofcontents

\renewcommand{\logo}{\relax}  
\renewcommand{\hookAfterAbstract}{%
\vspace{5mm}
\centerline{\kern-2pc
{\it Dedicated to the memory of Rob Leigh (1964--2026)}}
}

\begin{document}
\maketitle

\section{Introduction}
\subsection{What is Quantum Gravity?}
This lecture is devoted to the problem of quantum gravity (QG) viewed as a gravitized quantum theory (GQ); that is, a quantum theory in which the probability measure is dynamical (if the quantum aspects of gravity are taken into account) --- generalizing 
the fixed Born measure, encapsulated by the Born rule of quantum theory of matter in a given classical spacetime. The ``smoking gun'' experimental evidence of this proposal (if it is indeed true!) is the phenomenon of intrinsic triple interference (which is forbidden in quantum mechanics and quantum field theory, given the quadratic nature of the Born rule). We will explain more precisely what we mean by a ``dynamical quantum probability measure'' in the course of this lecture.

But let us start by recalling that quantum theory is the indisputable theory of matter in classical spacetime and that there exists no observed conflict between quantum theory, including quantum field theory, and experiment. 
On the other hand, general relativity is the indisputable theory of classical spacetime with, in principle quantum, matter sources for which, likewise, there exists no conflict between with experiment.
However, conceptually there is a great tension between these two pillars of physics: spacetime physics is classical and background independent, with fixed spacetime polarization and dynamical geometry of spacetime, while quantum physics is intrinsically probabilistic (with interfering probabilities), endowed with a dynamical polarization (different polarizations being related by unitary transformations) and the fixed geometry of the space of states including the fixed (maximally symmetric, quadratic) rule for computing quantum probabilities --- the Born rule.

Quantum gravity can be defined as the yet to be formulated theory that represents a union of quantum theory and spacetime physics~\cite{Hubsch:2026The}. At the moment, research on quantum gravity is mainly theoretical, and quantum gravity currently does not have any experimental basis (except, perhaps, for the observation of the cosmological constant, which can be tied to the quantum phenomenon of vacuum energy, as well as the observed masses and interactions of elementary particles~\cite{Hubsch:2024agh, Hubsch:2026lot}). Yet, we do live in interesting times, as this summer school illustrates, in which searches for experimental effects of quantum gravity are underway (including searches for the entanglement of masses~\cite{Bose:2017nin, Marletto:2017kzi}, the ``atomicity'' of spacetime~\cite{Verlinde:2019xfb}, the role of gravity in the measurement problem~\cite{Penrose:2014nha} as well as the possible intrinsic triple interference in the context of massive quantum probes~\cite{Berglund:2023vrm}).

To {motivate the problem of quantum gravity} let us start with {the three fundamental constants} ``magic cube of physics''~\cite{Hubsch:2026lot}): { Newton's gravitational ${G}$, speed of light ${c}$, Planck's constant ${\hbar}$}. (In principle one should include the number $N$ of constituents as the fourth ``direction,'' given the fact that all known vertices of the ``magic cube of physics'' have a statistical physics version, and also, that quantum gravity, both relativistic and non-relativistic, might have unique entropic, information theoretic, statistical and thermodynamic properties.) 

1) $\boldsymbol c$ relates space and time --- feature of spacetime ``stuff'' (``structure constant'' of spacetime
that converts from measurement of time
to measurement of space) and of the causal structure in spacetime

2) $\boldsymbol G$ measures the response (``elasticity'') of spacetime geometry to the presence of matter and makes causal structure dynamical (gravity tilts light cones)

3) ${\boldsymbol\hbar}$ contextually distinguishes between possible and actual (observed with some intrinsic probability)  histories of time evolution of matter degrees of freedom (also, it represents the atom of action --- underlying the atomistic nature of matter)

Note the fundamental dichotomy: {\it spacetime is classical} (classical spacetime is where physical events are observed), {\it matter is quantum} (atomistic). 
({Spacetime can be viewed as an ``index set'' for quantum matter.})
Also, spacetime is a (dynamical) arena for physics; matter makes physics happen in spacetime.
Each fundamental constant defines an axis of the ``cube of theories/frameworks''~\cite{Hubsch:2026The}.
There are, in principle, eight fundamental theories/frameworks --- and six theoretical frameworks have been realized so far: 
{\it 
 Classical mechanics,
 Newtonian gravity ($\boldsymbol G$), 
 Classical Field theory/Special Relativity ($\boldsymbol c$),  
 General relativity (GR $\sim$ ``$\boldsymbol G,\boldsymbol c$''), 
 Quantum mechanics ($\boldsymbol \hbar$), 
 Quantum field theory (QFT $\sim$ ``$\boldsymbol c,\boldsymbol\hbar$'')
.}
Note: QFT in curved spacetime with a dynamical spacetime is part of the QFT formalism, where, for a given curved spacetime background, the quantum inner product is used to evaluate the expectation value of the stress tensor in Einstein's GR equations: $G_{\mu \nu} = 8 \pi G \langle T_{\mu \nu} \rangle$!
(From a foundational point of view, this is profoundly unsatisfactory, since the right-hand side, $\langle T_{\mu \nu} \rangle$, depends on the {\em\/quantum\/} state of the system, whereas the left-hand side is classical!)
{\it Obviously we need both the 
 relativistic  (``$\boldsymbol G,\boldsymbol c,\boldsymbol\hbar$'') and non-relativistic (``$\boldsymbol G,\boldsymbol\hbar$'') 
quantum gravity (QG).}
This schematic overview of the different possible frameworks in physics illustrates the (historically entrenched) separation of gravity from quantum.

Empirically, we see (currently) {no departure from canonical QFT (including quantum mechanics) as well as GR (including special theory of relativity)}. 
{However, the discovery of dark energy (cosmological constant, $\Lambda$/vacuum energy) might be viewed as the first observable quantum gravity effect. One can also extend this statement to the observed masses and interactions of elementary particles. We will discuss this topic in the second part of the lecture.}
What is obviously missing in this list is a theory/framework defined with all three fundamental constants (and its non-relativistic contraction).
{In other words, what is missing is {quantum spacetime}, quantum gravity and quantum cosmology~\cite{Hubsch:2026The}.}

This new theoretical framework 
(``$\boldsymbol G,\boldsymbol c,\boldsymbol\hbar$''---{\em\/the\/} fully relativistic quantum theory of gravity (QG), and its non-relativistic limit/contraction, 
``$\boldsymbol G,\boldsymbol\hbar$,''
which is a non-relativistic quantum theory of gravity,
should contain, respectively and in appropriate limits: Quantum Field Theory (QFT), quantum mechanics (QM), General Relativity (GR), classical field theory (such as electromagnetism (EM)) and special relativity (SR), as well as Newtonian gravity and Galilean physics. However and as is well known, 
the characteristic scales of quantum gravity are usually taken to be:
$\ell_P =\sqrt{\hbar G/c^3}\sim 10^{-35}$\,m, 
$t_P =\sqrt{\hbar G/c^5}\sim 10^{-43}$\,s and 
$E_P = \hbar/t_P =\sqrt{\hbar c^5/G}\sim 10^{19}$\,\GeV.
Given these values, it seems hopeless to probe such spacetime and energy-momentum scales empirically.
One might therefore be inclined to deem QG as irrelevant to all practically feasible intents and purposes. 
We will argue that this is definitely not the case, because, as we will show, there are other much lower energy scales that are associated with QG, as well as new observables that are not visible in the non-quantum-gravitational physics.
We will also see that QG is also characterized with a Cardinal number $\mathcal N$~\cite{Freidel:2026wyx}, related to the intrinsic entropic properties of quantum spacetime and gravity.
{From a structural point of view as well as cosmologically, QG represents the ``original/initial'' physics that gets diversified in various physical limits}. 
From this viewpoint, {everything in} the magic cube of {physics
is a left-over (limiting case) of quantum gravity}: 
{quantum spacetime (currently not directly explored in experiments), quantum matter, origin of space, time, inertia and the quantum.}

{Of course, physicists have developed many approaches to the problem of quantum gravity since the development of quantum mechanics and quantum field theory. Here are at least two dozen (plus) approaches to QG, some well known and some less known}:
{Effective field theory (EFT) approach, asymptotic safety, supergravity, string theory, holography (AdS/CFT and generalizations), Euclidean quantum gravity, 
topological (and categorical) quantum field theory, canonical quantum gravity, loop quantum gravity (Hamiltonian/spin networks and covariant/spin foams), 
causal sets, quantum cosmology, group field theory, emergent gravity 
in condensed matter, Regge calculus, (causal) dynamical
triangulation, non-commutative geometry, twistor theory, Ho\v{r}ava--Lifshitz, analogue gravity models, 
modified/massive gravity, gauge theories of gravity, non-local theories of gravity,
shape dynamics, entropic gravity, quantum gravity phenomenology, quantum graphity, postquantum theory of gravity, quantum gravity as gravitized quantum theory, etc.}

{All these approaches have developed various technical strategies in order to address one of the following questions:}
{\it In the spacetime sector}: {resolution of singularities (black hole and cosmological), quantum black holes (including the black hole, BH, entropy and the associated ``information puzzle''), 
astrophysics of the (resolved) BH singularity, cosmology of the (resolved) initial singularity, fine tuning of the initial state, early universe cosmology,
relevance of quantum gravity for structure formation,
quantum structure of spacetime and its phenomenology, the vacuum energy problem\dots} 
{\it In the matter sector}: {hierarchy of scales,
origin of the Standard Models of particle physics and cosmology, masses and couplings of fundamental particles, dark matter and dark energy, baryogenesis\dots} 
On top of this, there are 
{\it conceptual questions (that are sometimes addressed in some of these approaches)}, about understanding:
{the origin of quantum theory, the quantum/classical transition, the quantum measurement problem, spacetime topology change, problem of time, closed time-like curves (CTCs), the origin of spacetime, the origin of inertia, etc.}

\subsection{Quantum Gravity (QG) is Gravitized Quantum Theory (GQ)}
The {main lesson} 
of this lecture is that among all these approaches to QG there is one that has something distinguishing, by claiming that the word quantum in ``quantum gravity'' refers to a quantum theory with a dynamical and contextual probability rule and
intrinsic triple and higher order interferences, which are equal to zero, by the definition of the canonical Born rule, in all canonical quantum approaches.
That claim stems from the general observations that we have already mentioned: Spacetime ($x$) physics is classical, non-probabilistic, but background independent (generally covariant), while quantum physics is fundamentally probabilistic and contextual, but with a fixed Born rule for the computation of probabilities. Then the claim that {quantum gravity (QG) is ``gravitized quantum theory (GQ)''}
{with a dynamical and contextual Born rule (which then {\it implies} intrinsic triple and higher order quantum interferences)} is simply the consequence of the fundamental (yet apparently contradictory) properties of spacetime physics and quantum physics, taken together. This, on one hand, looks like something extremely naive, but also extremely radical.

Apart from the (still unobserved!) effect that for massive quantum objects in an (triple slit) interference experiment one should observe the new phenomenon of intrinsic triple interference, another claim will be that ``gravitized quantum theory'' leads to explicit formulae for the observed cosmological constant as well as the Higgs mass, and masses and mixing matrices of quarks and leptons, {together with a predictions for still directly unobserved neutrino masses}~\cite{Hubsch:2024agh, Hubsch:2026lot}.
Apart from motivating the dictionary ``QG=GQ'' from the geometric properties of quantum theory, in the first part of the lecture, we will use the evaluation of the cosmological constant (cc) to argue for the same dictionary (and then extend it to the evaluation of the masses of elementary particles).

Then we will present an explicit realization of
QG=GQ in the context of an intrinsically non-commutative formulation of string theory called {metastring theory (and its zero-mode limit, the theory of metaparticles)} living in {quantum (modular) spacetime}. We will also discuss the relevance of this formulation of string theory rooted in the foundations of quantum theory (in which the same modular spacetime appears) for the problem of (fuzzy) dark matter as well as the problem of 
(in general, time-varying) dark energy. {We will note that quantum theory implies a new view of spacetime, by introducing a concept of dual spacetime ($\tilde{x}$, {with} $[x,\tilde{x}]=i \lambda^2$), which explicitly appears in metastring theory. Then dual fields, implied by the new structure of dual spacetime appear as ideal candidates for fuzzy dark matter, and the curvature of dual spacetime as the origin of dark energy. We will also emphasize that dual spacetime provides a new view on the measurement problem in quantum theory as well as the quantum-to-classical transition via the physical process of ``integrating out'' the dual spacetime coordinates $\tilde{x}$.}
{From this point of view, quantum theory stems from the compatibility of fundamental length/time and Lorentz symmetry and gravitized quantum theory (in the context of a generally curved spacetime) defines quantum gravity, and implies dynamical and contextual generalization of the Born rule, while quantum measurement and the quantum to classical transition come from averaging over the dual spacetime coordinates, revealing the relevance of quantum gravity for quantum foundations and all of quantum physics.}

This lecture is based on our work presented in Refs.~\cite{Awata:1999dz, Minic:2002pd, Minic:2003en, Minic:2003nx, Minic:2004rj, Jejjala:2007rn, Freidel:2014qna, Freidel:2013zga, Freidel:2015pka, Freidel:2017nhg, Freidel:2016pls, Freidel:2017wst, Freidel:2017xsi, Minic:2020oho, Berglund:2022qcc, Berglund:2022skk, Berglund:2023vrm, Freidel:2022ryr, Berglund:2022qsb, Berglund:2023gur, Hubsch:2024agh, Berglund:2025qyo, Hur:2025lqc, Hubsch:2026lot, Bhatta:2026wuz, Hubsch:2026qfj, Freidel:2026wyx}. 
A more complete set of references can be found in those papers.

\section{From Geometry of Quantum Theory to Gravitized Quantum Theory}

\subsection{Geometry of Quantum Theory and Beyond}

In this section we present a ``bottom-up'' rationale for ``gravitization of quantum theory'' based on the geometry of quantum theory~\cite{Minic:2003en, Minic:2003nx, Minic:2004rj}.
{The geometry of quantum theory} (as reviewed by Ashtekar and Schilling~\cite{Ashtekar:1997ud}) is captured by maximally symmetric complex projective spaces $\mathbb{CP}^N$, with Fubini-Study (FS) metric, which is directly related to the maximally symmetric Fisher metric of information theory~\cite{Wootters:1981ki}, rooted in the central limit theorem, as represented by the following formula
\begin{alignat}9
\rd s_F^2 &= \sum_i \frac{\rd p_i^2}{p_i},&\qquad  \sum_i p_i &= 1,
\intertext{where $p_i$ are probabilities. Let $p_i \equiv x_i^2$ so that we have a sphere in a Euclidean space}
\rd s_F^2 &= \sum_i \rd x_i^2,&\qquad \sum_i x_i^2 &= 1.
\end{alignat}
If $i=1,...,2(N{+}1)$, ($x_i$s are the real and imaginary parts of the wavefunction), then we have an odd-dimensional sphere $S^{2N+1}$, which is always a $U(1)$ bundle {over} $\mathbb{CP}^N$ (with FS metric). {The compatibility of Fisher's metric with the symplectic form --- which governs the equations of motion --- gives the complex structure; that is the $i$ in the Schr\"{o}dinger equation.}

The Schr\"{o}dinger equation is the geodesic equation on $\mathbb{CP}^n$ and the Born rule is the FS distance on $\mathbb{CP}^n$,
\begin{equation}
\rd s_{FS}^2 (1,2) = 4\big(1 - |\langle \psi_1| \psi_2 \rangle|^2\big).
\end{equation}
Note that complex projective spaces are cosets: $\mathbb{CP}^n = U(n+1)/U(n) \times U(1)$. Here 
$U(n+1)$ represents unitary evolution,
$U(n)$ the general, non-Abelian, Berry phase and 
$U(1)$ --- the complex phase of the wave function.
One can understand entanglement as a Segre embedding of the product of lower dimensional $\mathbb{CP}^{n}$s into a higher dimensional $\mathbb{CP}^{N}$. ({In case we work with mixed states, we need to use density matrices, in which the geometry of density matrices is represented by the Bures metric --- a direct analogue of Fubini-Study/Fisher metric}).
One has (following Aharonov and Anandan~\cite{Aharonov:1987Pha} as well as~\cite{Minic:2003en, Minic:2003nx, Minic:2004rj}) 
\begin{equation}
    2 \hbar\,\rd s_{FS} = \Delta E\,\rd t,
\end{equation}
where $\Delta E$ is the dispersion of energy,
and $\rd s_{FS}$ is the Fubini-Study metric on $\mathbb{CP}^n$
(or the statistical Fisher metric).
In the context of quantum spacetimes one should allow for topology change, in which case there is no unique timelike Killing vector, and thus $\Delta E$ is state dependent, so the quantum geometry is state dependent, and therefore, dynamical. 
{This leads us to a generally covariant quantum theory with a dynamical and contextual Born rule.}

What is most important is the following: {\it Gravity violates the crucial underlying assumptions of Chentsov's theorem about the uniqueness of the Fisher metric}~\cite{Berglund:2025qyo, Berglund:2025yoy}, where the
Chentsov theorem states that: {The Fisher metric is the unique information metric under sufficient statistics and identical independent measurements}. Here 
({\small\bf1})~Data is a set of permanent results from {\em\/independent identically distributed\/} (``i.i.d.'')\ measurements: In quantum gravity the data cannot be i.i.d., but instead the process of data gathering is intrinsically non-Markovian, as each successive recording of a data point affects the next measurement.\footnote{\label{fn:tail}This is due to the equivalence principle, which implies that any storage of data requires energy, which is a gravitational charge and thus back-reacts --- gravity cannot be screened. This also implies that every entity (Wheeler's ``it'') has an information (``bit'') tail of all of its past interactions, its (cumulative) gravitating energy bound by the age of the Universe.}
({\small\bf2})~Sufficient statistics cannot be generated and passed between observers in quantum gravity due to different boundary conditions and a dynamical causal structure.
{\it As a result, the question of whether the Born rule is fixed or dynamical in quantum gravity becomes an empirical question.} 

What would be the first experimental consequence of ``dynamical Born rule'' or ``gravitized quantum theory''~\cite{Berglund:2023vrm}?
The answer to this question was already mentioned at the beginning of this lecture:
{\it Triple and higher-order quantum interference measure the departure from the Born rule, because the Born rule does not allow for any triple and higher order interference by its quadratic nature.} (The experiment designed to test possible triple interference with massive quantum probes could be realized in the next few years~\cite{Berglund:2023vrm} and it complements the experiments proposed to observed entanglement of masses~\cite{Bose:2017nin, Marletto:2017kzi}.)
Current experimental bounds (all based on electromagnetic probes) of the Born rule are rather weak ($10^{-3}$ is the ratio of the triple interference and the canonical quantum prediction)~\cite{Berglund:2023vrm}. Neutrino bounds are expected to be
surprisingly similar (and to be measured at JUNO)~\cite{Huber:2021xpx}.
{\it At the moment, there are no experimental tests of the Born rule with massive quantum probes.}
Note that in order to do those experiment properly we need a theory that is going to compute triple interference for us. Without such a theory (presented in what follows) the current bounds are not physically meaningful.

Let us discuss this in more detail~\cite{Sorkin:1994dt}: Classically, we have the
addition of probabilities
\be
P_{n}(A,B,C,\cdots) \,=\, P_{1}(A) + P_{1}(B) + P_{1}(C) + \cdots\;,
\ee
for any number of paths.
Quantum mechanically, we have for two paths
$
P_{2}(A,B) = |\psi_A + \psi_B|^2 \vphantom{\Big|}$
or more explicitly
\be
{|\psi_A|^2} + 
{|\psi_B|^2} + 
{(\psi_A^*\psi_B^{\phantom{*}} + \psi_B^*\psi_A^{\phantom{*}})}
\equiv P_{1}(A) + P_{1}(B) + I_{2}(A,B),
\ee
where the last term
\be
I_{2}(A,B) = P_{2}(A,B)-P_{1}(A)-P_{1}(B),
\ee
is the ``interference'' of the two paths $A$ and $B$.
{\it Thus, non-vanishing double-path interference, 
$I_{2}(A,B)\neq 0$, distinguishes quantum from classical theory.}

In quantum theory, given its maximally symmetric geometry, the quadratic {\bf Born rule}, fixed by this geometry, dictates that all the superimposed paths only interfere with each other 
in a pairwise manner.
For instance, for three paths we have
$P_{3}(A,B,C) = |\psi_A {+} \psi_B {+} \psi_C|^2$
\be
P_{2}(A,B) + P_{2}(B,C) + P_{2}(C,A) 
- P_{1}(A) - P_{1}(B) - P_{1}(C),
\label{eq:three-slit}
\ee
where only pairwise interferences between the pairs $(A,B)$, $(B,C)$, and $(C,A)$ appear.
It is clear from the above that in order for there to be a non-linear correction in an interference pattern the Born rule must be relaxed.  

Consider {\it a triple slit experiment}:
Since only pairwise interferences between the pairs $(A,B)$, $(B,C)$, and $(C,A)$ appear, it makes sense to define any deviation from this relation as the intrinsic
triple-path interference $I_{3}(A,B,C)$~\cite{Sorkin:1994dt}
\be
P_{3}(A,B,C)
-P_{2}(A,B)
-P_{2}(B,C)
-P_{2}(C,A)
+P_{1}(A)
+P_{1}(B)
+P_{1}(C).
\label{e:I3}
\ee
(This can be easily generalized for the case of $n$-paths.)
For both classical and quantum theory, this intrinsic triple-path interference is zero for any triplet of
paths. {Thus: experimental confirmation of $I_3=0$ would be a confirmation of the Born rule.}  
As already mentioned, rather weak bounds are currently placed on the parameter $\kappa$ that ``measures'' intrinsic triple interference ($\kappa \sim 10^{-3}$)
in photonic experiments (see the discussion in~\cite{Huber:2021xpx, Berglund:2023vrm}), with 
\be
\kappa = \dfrac{\varepsilon}{\delta}, \quad \varepsilon =  I_3(A,B,C), \quad \delta  =  |I_2(A,B)| + |I_2(B,C)| + |I_2(C,A)|.
\ee

The claim~\cite{Berglund:2023vrm} is
that {with quantum gravitational degrees of
freedom turned on, one can get $I_3 \neq 0$,}
but for that one needs gravitized quantum theory, with
{\it (in principle) observer dependent spacetimes (Hilbert spaces) and a dynamical, contextual, Born rule}.
The generalized probability in this approach to quantum gravity is given by analogy with non-linear optics~\cite{Namdar:2021czo, Berglund:2023vrm}, which, geometrically, looks very Finsler-like
\be
  P =    g_{ab}(\psi)\, \psi_a \psi_b \equiv \delta_{ab}\, \psi_a \psi_b + \gamma_{abc}\, \psi_a \psi_b \psi_c+\dots
   ,
\label{e:deformP}
\ee
where $a,b,c$ are state-space indices and with (schematically) the following evolution equation which adds to the usual Schr\"{o}dinger's equation a contribution from the so-called Nambu quantum theory~\cite{Minic:2002pd, Minic:2020zjb},
\be
\frac{\rd\psi_a}{\rd\tau} = E_{ab} \psi_{b} 
+ \Gamma_{abc}\, \psi_b \psi_c,
\label{e:deformDpsi}
\ee
where $\tau$ is the appropriate evolution parameter (and higher order generalizations), and $E_{ab}$ and $\Gamma_{abc}$ model-specific kinematic and interaction coefficients.
This equation generalizes the geometric view of Schr\"{o}dinger's evolution as a geodesic equation on 
$\mathbb{CP}^N$,
for a fixed Hilbert space.

The above multi-linear generalization of Schrodinger's equation is motivated by the so-called Nambu mechanics and the
Nambu bracket~\cite{Nambu:1973qe}, a ``triple'' generalization of the Poisson bracket.
$\{f, g, h\} \equiv \epsilon_{ijk}
(\pa_if)(\pa_j g)(\pa_k h)$.
A canonical example of Nambu's dynamics is given by an asymmetric top whose equations of motion can be written as
$\rd O/\rd t \equiv \{O, H_1, H_2\}$
where $H_1 = a L_1^2 + bL_2^2 + c L_3^2 \equiv E$
and $H_2 = L_1^2 +L_2^2 +L_3^2 \equiv \vec{L}^2$ and where $O$ stands for $L_1, L_2, L_3$.
In order to obtain
Nambu quantum theory in Schr\"{o}dinger's representation, one just replaces $L_1, L_2, L_3$
by $\psi_1, \psi_2, \psi_3$, as was done in~\cite{Minic:2002pd}.
In the next section we will discuss a cubic matrix representation of this dynamics, which will lead us to the theory of
cubic observables needed for the discussion of triple interference~\cite{Bhatta:2026wuz}.

Note: {\it Effective triple interference indeed occurs and has been observed
in non-linear optical media~\cite{Namdar:2021czo}.}
Instead of $\psi$-waves one has non-linear waves and instead of probability $P$ one has non-linear/cubic energy density.
This non-linear optics example is quite instructive. Geometrically, in the realm of linear optics an analogue of the Bloch sphere ($\mathbb{CP}^1$) is the Poincar{\'e} sphere of polarization. This direct analogue of the Bloch sphere in quantum theory gets deformed in non-linear optics in the context of an effective triple interference.

Inspired by the observation of an effective triple interference in non-linear optics, in which the equation of motion for the amplitudes of three interfering electric fields looks like the above Nambu--Schr\"odinger equation, we have proposed to perturb the canonical Schr\"{o}dinger evolution by 
a Nambu-like quantum theory (which knows about $\psi_3$,
responsible for the ``wave-like features of quantum spacetime'') in order to model
intrinsic triple interference with massive quantum probes~\cite{Berglund:2023vrm}. The ``smoking gun'' effect involves the disappearance of fractional images of the diffraction grating in the non-linear generalization of the Talbot effect, and this signal cannot be simulated by decoherence.

In gravitized quantum theory we expect the complex projective spaces to be
generalized (for example: the Bloch sphere could become a Riemann surface of arbitrarily high genus, of some Finsler-like geometric generalization that takes into account the existence of $\psi_3$).
By re-summing an infinite number of handles, that is by re-summing an infinite number of multilinear extensions one would in principle obtain a Euclidean Finsler-GR-like theory
in the general space of states (that includes $\psi_3$, and higher order generalizations).
Canonical quantum theory might naturally emerge in the maximally symmetric limit (by averaging over the infinite number of handles), and the classical limit might correspond to the presence of topological branching in the context of this general and dynamical geometry of quantum states.

Be that as it may, the important point regarding intrinsic triple interference in massive quantum probes is that one could propose a ``smoking gun'' observation
{in term of the generalization of the linear Talbot effect on a diffraction grating into a non-linear Talbot effect.}
{As already emphasized, the effect of decoherence is different from the observable signatures of the non-linear Talbot effect, which are represented by the elimination of certain fractional images of the diffraction grating~\cite{Berglund:2023vrm}}
{One may view this realization of intrinsic triple interference with quantum gravitational degrees of freedom as being analogous to a non-linear ``quantum spacetime medium'' in the non-linear optics experiment.}
{Note that in all this we are going beyond the traditional generalized probability theories (GPT).}
Finally, a comment about the relevant energy scale for this non-linear Talbot effect: The computation of the vacuum energy/cosmological constant (that follows below), suggests a low energy scales of quantum gravity is $10^{-3}$\,\eV or
$10^{-4}$\,m. Thus, we expect that triple interference effects with massive quantum probes can be found at such a low energy scale, but only if one looks at new observables to be discussed in what follows.\footnote{We should note that probabilities might become indeterminate in the context of quantum gravity, as argued in~\cite{Chang:2012we}, and more recently in~\cite{Castro-Ruiz:2026opu}.}

\subsection{Dynamics of the Density Cube, Cubic Observables and Triple Interference}

{{A consistent model of triple-interference~\cite{Bhatta:2026wuz}}} can be formulated using {\bf ``density cubes''}; see~\cite{Dakic:2014ntj}.
in which the two-index density matrix $\rho_{ij}$ of canonical quantum mechanics (QM) is 
extended to the three-index density cube
$\rho_{ijk}$,
where the subscripts are Hilbert space indices.
The inner product between two cubes $A_{ijk}$ and $B_{ijk}$ is defined as~\cite{Bhatta:2026wuz}
\begin{equation}
(A,B) = \sum_{ijk} A_{ijk}^*B_{ijk},
\end{equation}
and the expectation value of observable $X_{ijk}$ 
for the density cube $\rho_{ijk}$ is given by
$\langle X\rangle_\rho = (\rho,X)$.
To ensure the reality of this expectation value, we 
demand both the density cube $\rho_{ijk}$ and
the observable $X_{ijk}$ to be ``hermitian,'' 
where we define a cube $A_{ijk}$ to be hermitian when
for any permutation $\pi$ of the three (arbitrary) indices it satisfies~\cite{Bhatta:2026wuz}
\begin{equation}
A_{\pi(ijk)} 
=
\begin{cases}
A_{ijk}   & \mbox{if $\pi$ is an even permutation} \\
A_{ijk}^* & \mbox{if $\pi$ is an odd permutation} 
\end{cases}
\label{CubeHermiticity1}
\end{equation}
This guarantees that any transposition of the indices will complex conjugate the element so that
$(\rho,X)^* = (\rho,X)$,
and imposes the following conditions on the elements of a hermitian cube~\cite{Bhatta:2026wuz}
\begin{equation}
\begin{array}{l}
A_{iii}\in\mathbb{R}\;,\quad
A_{iij} = A_{iji} = A_{jii} \in \mathbb{R}\;,\\
A_{ijk} = A_{jki} = A_{kij} = A_{ikj}^* = A_{jik}^* = A_{kji}^*\;.
\end{array}
\label{CubeHermiticity2}
\end{equation}
These are the rank-3 analogs of the conditions $A_{ii}\in\mathbb{R}$, $A_{ij}=A_{ji}^*$ for hermitian matrices.

Define the ternary delta as
\begin{equation}
\delta_{ijk} = \begin{cases}
1 & \mbox{when $i=j=k$} \\
0 & \mbox{otherwise}
\end{cases}    
\end{equation}
and the ``trace'' of a cube as~\cite{Bhatta:2026wuz}
\begin{equation}
\Tr\,A = (\delta,A) = \sum_{i}A_{iii}\;.
\end{equation}
The ``diagonal'' element $\rho_{iii}$ 
of the density cube is identified as the probability that the 
outcome associated with the
$i$th path is obtained, so they are normalized to~\cite{Bhatta:2026wuz}
\begin{equation}
\Tr\,\rho = (\delta,\rho) = \sum_{i}\rho_{iii} = 1\;.
\label{TotalProb}
\end{equation}
It is assumed that the basis of the Hilbert space is fixed since this relation is not invariant under basis transformations.
The elements with two distinct indices $\rho_{iij}$ and $\rho_{ijj}$ describe the interference between the $i$th and $j$th paths. These are specified by $N(N-1)$ real parameters, matching
the number for the density matrix.
Indeed, the diagonal and two-district-index elements of the 
density cube can be mapped to the elements of the density matrix $\rho_{ij}$ via
\begin{equation}
\rho_{iii}=\rho_{ii},\;\;
\rho_{iij}=\sqrt{\frac{2}{3}}\,\mathrm{Re}[\rho_{ij}],\;\;
\rho_{ijj}=\sqrt{\frac{2}{3}}\,\mathrm{Im}[\rho_{ij}],\;\;(i<j).
\label{MatrixCubeCorrespondence}
\end{equation}
The elements of the density cube with three distinct indices, $\rho_{ijk}$, are new degrees of freedom. 
They encode the triple-path interference of the $i$th, $j$th, and $k$th paths.
(Recall that for an $N$-level system a generic hermitian matrix $A_{ij}$ has $N^2$ real parameters, of which $N$ are the
diagonal elements $A_{ii}$, and $N(N-1)$ are the real and imaginary parts of the off-diagonal elements $A_{ij}$.
In contrast, a generic hermitian cube $A_{ijk}$ 
for an $N$-level system has $N(N^2+2)/3$ real parameters, 
of which $N$ are the diagonal elements $A_{iii}$, $N(N-1)$ are the elements with two identical indices $A_{iij}$ and $A_{ijj}$, and $N(N-1)(N-2)/3$ are the real and imaginary parts of elements with three different indices $A_{ijk}$.)

We will use the Nambu dynamics to define a consistent (probability conserving) dynamics of density cubes (with intrinsic triple interference).
The classical equation of motion based on the Poisson bracket 
is generalized in {\bf Nambu dynamics}~\cite{Nambu:1973qe} to 
\begin{equation}
\dfrac{\rd}{\rd t}\,\rho = \{\rho,H_1,H_2\}\;,   
\label{NambuCM}
\end{equation}
where the {\bf Nambu bracket} on the right-hand side is defined as 
\begin{equation}
\{A,B,C\} = \sum_{ijk}\varepsilon_{ijk}\,
\dfrac{\partial A}{\partial q_i}
\dfrac{\partial B}{\partial q_j}
\dfrac{\partial C}{\partial q_k}
\;.
\label{NambuBracket}
\end{equation}
This bracket satisfies the fundamental identity
\begin{equation}
  \{\{A,B,C\},D,E\} 
   =\{\{A,D,E\},B,C\} +\{A,\{B,D,E\},C\} +\{A,B,\{C,D,E\}\},
\label{NambuFundamental}
\end{equation}
which implies the Leibniz rule for the operator $\{*,H_1,H_2\}$,
justifying its identification with the time derivative.
The quantum version of Nambu dynamics is given formally by
\begin{equation}
\dfrac{\rd}{\rd t}\,\rho = i[\rho,H_1,H_2]\;,
\label{NambuQM}
\end{equation}
where $\rho$, $H_1$, and $H_2$, are all hermitian cubes,
and $[A,B,C]$ is the ternary commutator of cubes, which we will call the ``termutator'' for short, defined as
\begin{equation}
[A,B,C] = ABC + BCA + CAB - ACB - BAC - CBA\;.
\end{equation}
The termutator maintains the antisymmetry of the Nambu bracket so that if any two entries are the same, it is automatically zero, ensuring that the two Hamiltonians are conserved since $[H_1,H_1,H_2]=[H_2,H_1,H_2]=0$.
How is the ternary product of three cubes $ABC$
defined?
    
There are several requirements that the ternary product should satisfy.
The first condition is that
it must be tri-linear in the three cubes
that constitute the product.
Second, the resulting termutator must be such that the right-hand side of Eq.~\eqref{NambuQM} is hermitian 
so that the hermiticity of the density cube is maintained under time evolution.
Third, the termutator of hermitian cubes must
be traceless so that the total probability, Eq.~\eqref{TotalProb}, 
is also conserved.
Fourth, the {\bf fundamental identity} must hold,
\begin{equation}
  [[A,B,C],D,E] 
  = [[A,D,E],B,C] +[A,[B,D,E],C] +[A,B,[C,D,E]]\;,
\label{FundamentalNambuCommutator}    
\end{equation}
so that the operator $i[*,H_1,H_2]$ satisfies the Leibniz rule, just like the Nambu bracket.
The fifth and final requirement is the
ternary product to be ``associative'' in the sense that
\begin{equation}
(ABC)DE = A(BCD)E = AB(CDE) = A(DCB)E.
\label{Associativity}
\end{equation}
The ternary product introduced by Kawamura (and discovered independently in~\cite{Bhatta:2026wuz})
satisfies these properties~\cite{Bhatta:2026wuz}
\begin{equation}
(ABC)_{ijk} \;=\; 
\sum_\ell A_{ij\ell}B_{i \ell k}C_{\ell jk}\;,  
\label{KawamuraProduct}
\end{equation}
where repeated indices are not automatically summed, that is, $i,j,k$ are free rather than dummy indices.
Note that this is an obvious analogue of the product of two matrices. (An analogue of this works for hypercubes or rank-$n$ ``matrices.'')
Under permutations of the indices,
\begin{equation}
\begin{gathered}
(ABC)_{jik} = (ACB)_{ijk}^*,\quad
(ABC)_{kji} = (CBA)_{ijk}^*,\quad
(ABC)_{ikj} = (BAC)_{ijk}^*,\\
(ABC)_{jki} = (BCA)_{ijk},\quad
(ABC)_{kij} = (CAB)_{ijk},
\end{gathered}
\end{equation}
which ensures that $i[A,B,C]$ will be hermitian if $A$, $B$, and $C$ are. 
The trace of the ternary product of three cubes is
$
\Tr(ABC)
= (\delta,ABC) 
= \sum_{ij}A_{iij}B_{iji}C_{jii}
$
analogous to the trace of matrices.
The trace of the ternary product of three hermitian cubes does not depend on the ordering of the cubes:
$
\Tr(ABC)=\Tr(BCA)=\Tr(CAB)
=\Tr(ACB)=\Tr(BAC)=\Tr(CBA).
$
Therefore, $\Tr\,[A,B,C] = 0$.    
    
Let us look at the $N$-level system.
Let $(E^{abc})_{ijk} \;=\; \delta^a_i\delta^b_j\delta^c_k,$ that is, 
$E^{abc}$ is an $N\times N \times N$ cube with the $abc$ element equal to $1$, and all other elements equal to $0$. Then, the space of all $N$-level hermitian cubes is spanned by the 
following set of basis cubes~\cite{Bhatta:2026wuz}
\begin{equation}
\begin{aligned}
E^a & =   E^{aaa}\;,\qquad
F^{ab} = \dfrac{1}{\sqrt{3}}\big(
E^{aab} + E^{aba} + E^{baa}
\big) \;,\\
J^{abc} & =   \dfrac{1}{\sqrt{6}}
\big(E^{abc} + E^{bca} + E^{cab} + E^{acb} + E^{bac} + E^{cba}
\big) \;,\\
K^{abc} & =  \dfrac{-i}{\sqrt{6}}
\big(E^{abc} + E^{bca} + E^{cab} - E^{acb} - E^{bac} - E^{cba}
\big),
\end{aligned}
\end{equation}
where differing superscripts have different values.
Note that $F^{ab}$ and $F^{ba}$ are different cubes, but
$J^{abc}$ and $K^{abc}$ are respectively symmetric and antisymmetric
under permutations of the superscripts.
For the basis $\{E^a,\,F^{ab},\,J^{abc},\,K^{abc}\}$,
the structure constants
\begin{equation}
i[A,B,C]\;=\;f_{ABCD}D,
\end{equation}
(of this ternary or Nambu--Lie algebra) are found to be totally antisymmetric in the four indices, so we will only specify
the ones that cannot be obtained by a permutation of the four cubes.
They are
\begin{equation}
\begin{aligned}
i[J^{abc},J^{abd},J^{acd}] &\;=\;
i[J^{abc},K^{abd},K^{acd}]  \;=\; -\tfrac{1}{6}K^{bcd}\;,
\\
i[J^{abc},J^{abd},K^{acd}] &\;=\;
i[K^{abc},K^{abd},K^{acd}]  \;=\;  \tfrac{1}{6}J^{bcd},
\\
i[F^{ab},F^{ac},J^{abc}]   &\;=\; -\tfrac{1}{3}K^{abc}\;,
\end{aligned}
\label{TermutationRelations}
\end{equation}
where $a$, $b$, $c$, and $d$ are all different.
Using the above termutation relations, 
we find that the 4-dimensional subspace spanned by the following set is
a subalgebra on which the fundamental identity is satisfied:
\begin{equation}
\{F^{ab},F^{ac},J^{abc},K^{abc}\}\;.
\end{equation}
Another such set is
\begin{equation}
\{L^{abc},L^{abd},L^{acd},L^{bcd}\},
\label{CubicSpin}
\end{equation}
where each $L$ represents either a $J$ or a $K$, with the restriction that either one or three of the $L$s are $J$s, and are complemented by the remainder of $K$s.
The algebra spanned by Eq.~\eqref{CubicSpin} 
is the ``cubic spin algebra.''
Both these classes of subalgebras are simple.

Here are some examples of triple interference:
For $N=3$ consider the subalgebra spanned by
$\{F^{12},F^{13},J^{123},K^{123}\}$ and let $H_1=F^{12}$ and $H_2=F^{13}$.
Let~\cite{Bhatta:2026wuz}
\begin{equation}
\begin{split}
\rho(t) =
\psi_1(t) J^{123} + \psi_2(t) K^{123}\;,
\end{split}
\end{equation}
where $\psi_{1,2}(t)$ are both real.
Then, Eq.~\eqref{NambuQM} leads to~\cite{Bhatta:2026wuz}
\begin{eqnarray}
\dot{\psi}_1 = \frac{1}{3}\psi_2\;,\quad
\dot{\psi}_2 =  -\frac{1}{3}\psi_1\;,
\label{evolutioneq1}
\end{eqnarray}
that is, $J^{123}$ and $K^{123}$ oscillate into each other.
If we are to avoid using $F^{ab}$ as the Hamiltonian,
then we must have $N\ge 4$ for ternary dynamics to exist.
For $N=4$, consider the subalgebra spanned by 
$\{J^{123},J^{124},J^{134},K^{234}\}$ and let 
$H_1 = J^{123}$ and  $H_2 = K^{234}$. Let~\cite{Bhatta:2026wuz}
\begin{equation}
\rho(t) = 
\psi_1(t)J^{124} + \psi_2(t)J^{134}\;,
\end{equation}
where $\psi_{1,2}(t)$ are real.
Then, Eq.~\eqref{NambuQM} leads to~\cite{Bhatta:2026wuz}
\begin{eqnarray}
\dot{\psi}_{1} = \frac{1}{6}\psi_{2}\;,\quad
\dot{\psi}_{2} = -\frac{1}{6}\psi_{1}\;.
\label{evolutioneq4}
\end{eqnarray}
This describes the oscillation between
$J^{124}$ and $J^{134}$.
Thus, in this approach~\cite{Bhatta:2026wuz}, the termutation relations lead to
oscillations between pairs of triple-path interferences!

{ {Note: 
({\bf1})~We have introduced new observables, cubes (generalizing square matrices of quantum mechanics (QM)), but 
({\bf2})~we have also introduced new dynamics (QM for matrices retains classical dynamics)! Also, we emphasize basis dependence, and thus the contextual nature, of ``cubic'' probabilities.} One might ask: what is the physical meaning of ``cubes''? Why are they needed? These new ``cubic'' observables correlate, in the context of gravity, the prepared state (that is measured), and a back-reacted state. As already emphasized in our discussion of the Chentsov theorem in the realm of gravity~\cite{Berglund:2025qyo, Berglund:2025yoy}, this is because any recorded information in the measurement process is physical, carries energy (which is a gravitational charge), and thus back-reacts. In the usual quantum set-up the back-reacted state is identified by the prepared state, and that is why the ``cubic observables'' are invisible in non-gravitized, standard quantum theory. In standard quantum theory (including quantum field theory) one correlates the prepared state and what is measured through two-index (square matrix) observables. But we see that they are a special case of more general quantum observables. 
Also, one should note that back-reaction involves non-Markovian dynamics, which implies dependence of what is measured on the history of observation. This 
should lead to a practical implementation of these new observables and measurement procedures in all quantum experiments.

Another important comment regards the two ``Hamiltonians'' in the Nambu dynamics: $H_1$ could be taken to represent the usual Hamiltonian, and $H_2$ the gravitationally dressed Hamiltonian, to first order in the metric perturbation. (Or, one could use the fact that general relativity has two natural Hamiltonians, coming from the Hamiltonian and momentum constraints.) In general, we expect higher order corrections, and thus ``hypercube'' observables, and higher order (quartic, quintic, etc.) Nambu dynamics.
Note that without the experimental detection of cubic 
observables triple interference is simply invisible.
Similarly without the formalism outlined in this subsection, it is really impossible to establish the physical meaning of the current measurements of $I_3$.
The meaning bound on $I_3$, and thus on the direct test of the validity of the Born rule, can be only placed if the cubic observables (density cube, or the $S$-cube, as opposed to the $S$-matrix, etc.) are computed and measured.

Also we comment on the relation of the Nambu quantum theory and the standard quantum theory: one way we can see how the Nambu QM “reduces” to canonical QM is in the case of open systems. If one has an open system version of Nambu QM and one integrates out by ``gravitational decoherence'' all of the off-diagonal cubic entries except for the usual square matrix ones, then one would be left with an effective QM description (even though we think that this is also “unstable” to environmental decoherence to the classical, diagonal, entries). More formally, one could take the “classical” limit of quantum Nambu and then rewrite the classical Nambu dynamics using Poisson brackets, which one can always do, by Darboux's theorem (at least locally, in phase space), and then quantize that Poisson bracket in the usual way. This viewpoint opens up the sensitivity of what is measured to global structures in phase space, as well as the non-Markovian, history dependent, nature of the general measurement procedure.}
    
\section{The Cosmological Constant and Quantum Gravity}
\subsection{The CC Problem in QFT}

So far we have considered the ``bottom up'' theoretical reasons for ``gravitization'' of quantum theory as well as its experimental signatures and the new observables associated with those ``smoking gun'' signatures. Now we turn out attention to the already observed quantities, such as the accelerated expansion of the universe due to a non-vanishing vacuum energy, or alternatively the cosmological constant, as well as the observed masses of fundamental particles. The cosmological constant is the guide in this discussion, so that is where we start: First we overview its appearance in quantum field theory (QFT), then in quantum gravity (represented by string theory), and finally we outline its evaluation in the context of quantum gravity which leads (from a ``top down'' point of view) once again to the concept of ``gravitization'' of quantum theory.

The cosmological constant (cc), $\Lambda_{\rm cc}$, (a parameter in Einstein's equations,
$G_{\mu \nu} + \Lambda_{\rm cc} g_{\mu \nu} = 8 \pi G T_{\mu \nu}$) has been measured over the past 28 years using supernovae, cosmic microwave background (CMB) and the large scale structure of the universe.
It corresponds to the (quantum) vacuum energy $\Lambda_{\rm cc}/(8 \pi G) \sim (10^{-3}\,\eV)^4$. 
The natural Planckian value $(10^{19}\,\GeV)^4$ is $10^{124}$ times too big, exhibiting {\bf the cosmological constant problem}. {Given the fact that the cosmological constant is related to the size of the observable universe, as discussed in what follows, the physics question here is ``why is the Universe large, as opposed to having a Planckian size.'' In some sense, this problem is somewhat analogous to the problem of stability of atoms, which led to quantum theory. We would like to claim that the cosmological constant problem requires an analogous major conceptual development in physics.}
Note that we need to explain not only the observed value of the cosmological constant, but also its
radiative stability~\cite{Freidel:2026wyx}.

Let us start with the QFT vacuum partition function (of a free scalar field):

\begin{equation}
    Z_{\rm vac} = \int {\rm D}\phi~ e^{-\int\!\frac{1}{2}\phi (-\partial^2 + m^2) \phi} = \sqrt{\frac{\#}{ {\rm det}(-\partial^2 + m^2)}},
\end{equation}
which we can rewrite as
\begin{equation}
    Z_{\rm vac} =  e^{-\frac{1}{2}{\rm Tr\, log}(-\partial^2 + m^2)}.
\end{equation}
In momentum space, $-\partial^2 = k^2$, and also
\begin{equation}
    -\frac{1}{2} \log(k^2+m^2) = \int \frac{\rd l}{2l} e^{-(k^2+m^2)l/2},
\end{equation}
where the Schwinger parameter $l$ is a worldline parameter associated with a {particle (quantum of the field $\phi$)}.
Note that after taking the trace we have
\begin{equation}
    \int \frac{\rd^D k}{(2\pi)^D}\log(k^2 + m^2) = \int \frac{\rd^{D-1}k}{(2\pi)^{D-1}} \frac{\omega_k}{2},
\end{equation}
because
\begin{equation}
    \int \frac{\rd l}{2l}\int \frac{\rd k^0}{2\pi}e^{-(k^2+m^2)l/2} = \frac{\omega_k}{2},
\end{equation}
where $\omega_k^2 = k^2+m^2$ with $\omega_k$ equivalent to $k_0$ on-shell.
Thus, vacuum energy density in $D$ spacetime dimensions becomes
\begin{equation}
    \rho_0 = \int \frac{\rd^{D-1}k}{(2\pi)^{D-1}} \frac{\omega_k}{2} \sim \Lambda_D,
\end{equation}
where $\Lambda_D$ represents the volume of energy-momentum space. (This is equivalent to the formal sum $\sum_k \frac{1}{2} \hbar \omega_k $, with $\hbar=1$.)
This is a divergent expression (to be regularized) that leads to {the cosmological constant problem}~\cite{Weinberg:1988cp}.
The cosmological constant {in 4d Einstein's equations
($G_{ab} + \Lambda_{\rm cc} g_{ab} =8 \pi G_N T_{ab}$) is} $\Lambda_{\rm cc}\sim \rho_0 G_N \sim \rho_0 \ell_P^2$.

We can obtain the same result by looking at the vacuum partition functions~\cite{Polchinski:1998rq}. Note that the {\bf vacuum partition function}, $Z_{\rm vac}$, can be rewritten as
\begin{equation}
    Z_{\rm vac} =\bra{0}e^{-iH\tau}\ket{0} = e^{-i\rho_0 V_D},
\end{equation}
where $V_D$ is the volume of $D$-dimensional spacetime, and $\rho_o$ is the vacuum energy density.
Furthermore, $Z_{v\rm ac}=\exp{(Z_{S^1})}$ where $Z_{S^1}$ is the partition function on $S^1$ in the world-line formulation,
\begin{equation}
    Z_{s^1} = V_D \int\frac{\rd^D k}{(2\pi)^D} \int \frac{\rd l}{2l}e^{-(k^2+m^2)\frac{l}{2}}.
\end{equation}
Thus, the {vacuum energy density} is given by (leading to the same scaling as before)
    \begin{equation}
        \rho_0 = \frac{iZ_{S^1}}{V_d} \sim \Lambda_D.
    \end{equation}

\subsection{The CC Problem in Quantum Gravity}
Let us consider the above computation of the vacuum partition function in the context of a theory that can be viewed as, at least, a perturbative theory of quantum gravity, that is, string theory. For the case of a {\it bosonic string}~\cite{Polchinski:1985zf, Polchinski:1998rq}, instead of one particle we have an infinite tower of particles with mass spectrum --- (for example, graviton being given by $h =1, \bar h =1$)
\begin{equation}
    m^2 = \frac{2}{\alpha'}(h+\bar h - 2).
\end{equation}
Thus, summing over the physical string states gives
\begin{equation}
    \sum_{\rm p.s} Z_{S^1} = \sum_{h,\Bar{h}} V_D \int \frac{\rd l\, (2\pi l)^{-D/2}}{2l}\int \frac{\rd\theta}{2\pi}e^{i(h - \bar h)\theta} e^{-\frac{2}{\alpha'}(h+\bar h -2)\frac{l}{2}},
\end{equation}
where we have imposed the level matching $h=\bar{h}$ (or $\delta_{h,\bar{h}}$).
Define $\tau=\theta + i \frac{l}{\alpha'}\equiv \tau_1 + i \tau_2$.
We get the partition function of a bosonic string on $T^2$~\cite{Polchinski:1985zf, Polchinski:1998rq}
\begin{equation}
    Z_{T^2} = V_D \int \frac{\rd\tau\,\rd\bar{\tau}}{2\tau_2} (4\pi^2 \alpha' \tau_2)^{-D/2} \sum_h q^{h-1} \bar{q}^{\bar{h}-1},
\end{equation}
where $q\equiv e^{2\pi i\tau}$. This can be derived directly from the one-loop Polyakov path integral. 
Note that we also have (with $l\equiv\alpha'\tau_2$),
$(4\pi^2\alpha'\tau_2)^{-D/2} =\int\frac{\rd^Dk}{(2\pi)^D}e^{-k^2\frac{l}{2}}.$
Thus, as in QFT, we can rewrite  
\begin{equation}
Z_{T^2} \equiv V_D \int\frac{\rd^D k}{(2\pi)^D} f(k^2) \sim V_D \Lambda_D,
\end{equation}
with 
\begin{equation}
     \Lambda_D \equiv \int\frac{\rd^D k}{(2\pi)^D}; \quad f(k^2) \equiv \int_F \frac{\rd^2\tau}{2\tau_2} e^{-k^2 \alpha' \tau_2/2} \sum_h q^{h-1} \bar{q}^{h-1}
\end{equation}
where $F$ is the fundamental domain. 
Notice that $f(k^2)$ is dimensionless, so it does not contribute to the scaling of $Z_{T^2}$ and 
the vacuum energy $\rho_0 \sim Z_{T^2}/V_D$.
The only difference is that in QFT the region of integration is 
\begin{equation}
    |\tau_1|<\frac{1}{2},\quad\tau_2>0.
\end{equation}
In string theory, because of modular invariance~\cite{Polchinski:1998rq}, 
\begin{equation}
    |\tau_1|<\frac{1}{2},\quad |\tau|>1.
\end{equation}
So, the cosmological constant is UV finite (!) in string theory (viewed as a perturbative quantum theory of gravity), but still $\rho_0\sim Z_{T^2}/V_D \sim \Lambda_D$ --- {\it and thus, the cosmological constant (CC) is huge and the CC problem persists in string theory!}~\cite{Polchinski:1985zf, Polchinski:1998rq}. 
In the case of unbroken supersymmetry (SUSY) one has flat spacetime or AdS (if one turns on fluxes). If SUSY is broken one still has $\rho_0\sim \Lambda_D$ and a huge cosmological constant.

\section{Resolving the Cosmological Constant Problem and Beyond (and QG=GQ)}
\subsection{Quantum Gravity, Phase Space and Observation}
\label{s:GQ,PSO}

Given the crucial observation that the relevant partition function is proportional to the phase space volume, we see how to address the cosmological constant problem. Following~\cite{Freidel:2022ryr, Freidel:2023ytq} (see also~\cite{Berglund:2022qsb}) we thus return to $Z_{S^1}$, setting $m=0$ for convenience and with $p$ denoting the momentum, 
\begin{equation}
    Z_{S^1} = V_D \int \frac{\rd\tau}{2\tau}\int\frac{\rd^Dp}{(2\pi)^D}e^{-\frac{p^2 \tau}{2}}
\end{equation}
But the spacetime volume is given by $V_D = \int \rd^D q$. We therefore consider the {\bf phase space} expression
\begin{equation}
    Z_{S^1} = \int\frac{\rd\tau}{2\tau} Z(\tau),\quad
    Z(\tau) = \int\frac{\rd^D q}{(2\pi)^D}\int \rd^D p~ e^{-\frac{p^2\tau}{2}}
                \equiv \Tr\,e^{-\frac{p^2\tau}{2}},
\end{equation}
where ${\Tr}$ is in {\it phase space}. So let us postpone the integration over the Schwinger parameter (and absorb its result in the Newton gravitational constant when it appears).
In $D=4$ we have 
\begin{equation}
    Z(\tau) = \prod_{i=1}^4 \frac{1}{2\pi}\int_{-\infty}^\infty \rd q_i 
               \int_{-\infty}^\infty \rd p_i~ e^{-\frac{p_i^2\tau}{2}},
\end{equation}
or, by discretizing phase space,\footnote{This will be automatic when using modular variables in quantum theory or when using the metastring formulation of string theory, as we will discuss in what follows.}
\begin{equation}
    Z(\tau) = \left(\frac{\lambda\epsilon}{2\pi} \sum_{k,\tilde{k}\in {\mathbb{Z}}} 
    \int_0^1\rd x \int_0^1\rd\tilde{x}~ e^{-\frac{(\tilde{x}+k)^2\epsilon^2\tau}{2}} \right)^4,
\end{equation}
where $p\to \epsilon \tilde{x}, q\to \lambda x$ with $\lambda\epsilon= \hbar$.
This is divergent (an we will consider the regularization issues in what follows), but we can restrict the sum to finite range, {\bf modular regularization} (following papers on modular polarization in quantum theory and modular spacetime presented in~\cite{Freidel:2015pka, Freidel:2016pls}),
\begin{equation}
    Z(\tau) = \left(\frac{\lambda\epsilon}{2\pi} \sum_{k=0}^{N_q-1} \sum_{\tilde{k}=0}^{N_p-1} \int_0^1\rd x\,\rd\tilde{x}~ e^{-\frac{(k+\tilde{x})^2\epsilon^2\tau}{2}} \right)^4,
 \end{equation}
 where $N_q,N_p$ count the number of unit cells in the spacetime and momentum space dimensions, respectively.  
 Now, define 
 \begin{equation}
     l\equiv N_q \lambda,\quad {\rm and}\quad \Lambda \equiv N_p \epsilon,
 \end{equation}
 where $l^4\equiv V_4$ is the size (volume) of spacetime and $\Lambda^4$ is the size (volume) of energy-momentum space, and $N=(N_p N_q)^4\in \mathbb{Z}$.
Thus, 
\begin{equation}
    l^4 \Lambda^4 = N,\quad {\rm or} \quad \Lambda^4 = \frac{N}{l^4} .
\end{equation}
Now, there is actually an {\it upper bound on $\rho_0\sim \Lambda^4\leq \frac{N}{l^4}$} in $D=4$ due to $\exp(-p^2\tau/2)\leq 1$.
{\it Note: $N$ should be thought of as entropy: one can either be in a phase cell or not! Thus, there are $2^N$ possibilities, and its logarithm scales as N.} 
   
The same bound also holds in string theory  following our earlier calculation of the partition function of the bosonic string on $T^2$ in $D=4$,\footnote{The purely temporal/historical analogue of this bound was already seen in footnote~\ref{fn:tail}, on p.~\pageref{fn:tail}.}
\begin{equation}
    \rho_0 \leq \frac{N}{l^4}.
\end{equation}
(We will show that the same bound holds in QFT used to describe various cosmological phase transitions described by an effective potential.)
Note that in general, spacetime is dynamical, and being part of a covariant phase space, it should force momentum space, as well as entire phase space to be dynamical. Thus, the entropic $N$ should be related to the entropy associated with dynamical spacetime, that is, the gravitational entropy. Also, $N$ should be contextual, similar to the geometry of spacetime, and thus, via its entropic nature, which should also be contextual, the associated probability should be dynamical and contextual. This would imply a gravitization of quantum theory.
    
Given above comments, we now consider the {\bf Bekenstein bound} 
in a space with a cosmological horizon, i.e., assuming that the cosmological constant is positive and we have a de~Sitter (dS) spacetime~\cite{Freidel:2022ryr, Freidel:2023ytq}. ({\it This is a feature of semiclassical gravity, and also of gravitational thermodynamics.})
In static coordinates, dS spacetime metric is 
\begin{equation}
    \rd s^2_{\rm dS} = - \bigg(1-\frac{r^2}{r_{\sCH}^2}\bigg) \rd t^2 
                   + \frac{\rd r^2}{\big(1-\frac{r^2}{r_{\sCH}^2}\big)}+r^2\rd\omega^2_{S^2}
\label{e:dSmetric}
\end{equation}
where $l\equiv r_{\sCH}$, the cosmological horizon, is the size of the observed spacetime.
{\it By identifying the above quantum number $N$ with the gravitational entropy},  the {Bekenstein bound  ($S_{\rm grav} = \text{Area}/\ell_P^2$)} becomes
\begin{equation}
    N\leq \frac{l^2}{\ell_P^2}.
\end{equation}
(A side comment: we might have here an experimental consequence for black hole physics in terms of gravitational wave ``echoes''~\cite{Wang:2019rcf} --- in the quantum chaos phase, because $N$ is large, with a possibility of ``quantum scars'' in the Schr\"odinger picture.)
Coming back to the evaluation of the vacuum energy, let us combine the Bekenstein bound with the bound on $\rho_0$ ($\leq N/l^4$) to obtain (as expected on dimensional reasons from Einstein's equations)
\begin{equation}
    \rho_0\leq \frac{1}{l^2\, \ell_P^2}.
\end{equation}
{We see an explicit mixing of the UV ($\ell_P$) and the IR ($l$) scales}.
With the cosmological constant in $D=4$ dimensions, $\Lambda_{\rm cc}=\rho_0 \ell_P^2$ we then get the bound (that is model independent)
\begin{equation}
    \Lambda_{\rm cc} \leq \frac{1}{l^2} \equiv \frac{1}{N\, \ell_P^2}.
\end{equation}
Thus, the natural energy scale, $\epsilon_{\rm cc}$ associated with the vacuum energy density (and model independent) is 
    $\rho_0 = \epsilon_{\rm cc}^4\sim \frac{1}{l^2\, \ell_P^2}$,
(the corresponding natural length scale is $l_{\rm cc}\simeq 1/\epsilon_{\rm cc}$), and we get a {\bf see-saw formula} for the cosmological constant~\cite{Freidel:2022ryr, Freidel:2023ytq}, which remains true even in QFT associated with various cosmological phase transitions that might naively lead to the change the value of the vacuum energy --- we will comment on this important point more explicitly in what follows,
\begin{equation}
    l_{\rm cc}\simeq \sqrt{l\, \ell_P}.
\end{equation}
Note that the left-over integration over the Schwinger parameter can be absorbed in the renormalization of the Newton constant (and thus, it is implicitly in the UV Planck scale $\ell_P$). Also, we list the following observations:
\begin{itemize}[itemsep=-1pt, topsep=-1pt]
    \item With $l\sim 10^{28}$\,m we get $l_{\rm cc}\simeq 10^{-4}$\,m or $10^{-3}$\,\eV in agreement with observations. We will use the same reasoning for other predictions, such as masses of elementary particles.
    \item
    The result for the CC is technically natural, as  $\rho_0\to 0$ when $l\to\infty$, where $l$ is the IR scale.
    \item The CC is radiatively stable since there is no UV dependence in $1/l^2$ (we will comment on this important point more explicitly later in this lecture)
    \item The CC is small ($\Lambda_{\rm cc} \leq \frac{1}{l^2} \equiv \frac{1}{N \ell_P^2}$) because the universe is filled with stuff (large number of degrees of freedom (dof) $N \sim 10^{124}$, associated with the gravitational entropy and the cardinal number $N$ we will introduce later on)
    \item $N$ is large because its fluctuations scale as $\frac{1}{\sqrt{N}}$ as required by the stability of the universe. (This is similar to Schr\"{o}dinger's argument, ``Why are atoms small?'')
    \item $N_i$ (where $i$ indicates $t,x,y,z$) is $N^{1/4} \sim 10^{31}$ (which could be interpreted as an Avogadro number for spacetime atoms, and this might be relevant in considering the analogue of Brownian motion in quantum gravity\cite{Zurek:2020ukz}).
\end{itemize}
\vspace{2mm}
Note further the {\bf contextuality} of the above argument given the fact the measurement of a quantum observable depends on which commuting set of observable are within the same measurement set of observable, i.e., quantum measurements depend on the {\it context}:
\begin{itemize}[itemsep=-1pt, topsep=-1pt]
    \item First, $\epsilon$ is {\bf not} a cut-off, as $\epsilon$ and $\lambda$ can be arbitrary, and contextual, but correlate as they have to satisfy $\lambda\epsilon =\hbar$.

    \item Second, $\epsilon^4$ is replaced by $N$, which is the new quantum number, and the size of spacetime is given by the cosmological horizon $l=r_{\sCH}$, where $l \sim N^{1/2} \ell_P$.

    \item $N$ is determined by the Bekenstein bound, has an entropic character, is contextual, and is different (in principle) for different systems (as we will see in the discussion of masses of elementary particles). $N$ is related to the IR scale $l$ and UV scale $\ell_P$, which ultimately get mixed. However, the relevant IR and UV scales will change for different systems as the relevant number of degrees of freedom changes.
\end{itemize}
\vspace{2mm}
We stress that effective field theory (EFT) {\em\/cannot\/} ``see'' phase space and $N$ (EFT lives in classical spacetime, or momentum space) and it does not mix UV and IR.
In the context of a QFT computation, the partition function is defined as
$
Z(J) \equiv e^{i W(J)} = \int \rd  \phi~ e^{i [S(\phi) + J\phi]},
$
where $W(J)$ is the generating functional of vacuum correlation functions, and it represents a direct analogue of
the partition function for a particle on a circle, or a string on a torus.
Given $W(J)$, we can define its Legendre transform to obtain
$\Gamma(\phi)$, the effective action, as
$
\Gamma(\phi) \equiv W(J) - \int\rd^4x~ J(x) \phi(x).
$
The leading term in the expansion of $\Gamma(\phi)$ is the
effective potential,
$
\Gamma(\phi) \equiv \int\rd^4 x [-V_{\text{eff}}(\phi) +\dots],
$
the minimum of which defines the vacuum energy in QFT.
Then by introducing the Schwinger parametrization we can obtain that
$
\Gamma (\phi) \sim \int \rd^4 x \int \frac{\rd^4 k}{(2 \pi)^4}
\int \frac{\rd r}{r}~ e^{-U(k^2, \phi)\,r/2},
$
where the exponent in the above integral is bounded by 1. (We can also repeat the same logic at finite temperature.)
{By applying modular regularization to the crucial phase space factor together with the Bekenstein bound we get the already derived result for the bound on the vacuum energy.} We will say more about QFT and gravity in Section~\ref{s:PSC+}.

\subsection{From the Cosmological Constant to the Masses of Elementary Particles}
\label{s:CC-MEP}
The essence of the vacuum energy calculation is as follows: Start by looking at the vacuum partition function
$
Z_{\rm vac} =\bra{0}e^{-iH\tau}\ket{0} = e^{-i\rho_0 V_D}
$
where $V_D$ is the volume of $D$-dimensional spacetime, and 
$\rho_0$ is the vacuum energy density.
This can be rewritten in terms of one-loop partition function 
for particles ($p$): 
$
Z_{\rm vac}=\exp(Z_{S^1})\equiv \exp(Z_{p})
$; 
or strings ($s$): 
$
Z_{\rm vac}=\exp{(Z_{T^2})} \equiv \exp{(Z_{s})}
$. 
So, $\rho_0 \sim Z_{p,s}/V_D \sim \Lambda^D$ ($V_D \sim l^D$)
In both cases:
$
Z_{p,s} \sim V_D \int\frac{\rd^D k}{(2\pi)^D}... 
\sim l^D \Lambda^D.
$
{\it If one takes into account the modular regularization of the phase space volume: 
$l^D \Lambda^D =N$,}
as well as the gravitational/entropic nature of $N$ and its holographic scaling $N \sim l^{D-2}/\ell_P^{D-2}$,
in $D=4$ one obtains that $\rho_0 \sim 1/(l^2 \ell_P^2)$ and thus
$m_{\Lambda} \sim \sqrt{M M_P}$, with $M$ being the Hubble scale and $M_P$, the Planck scale:
$M=10^{-34}\,\eV$; $M_P=10^{19}\,\GeV$.
Note, $M$ and $M_P$ are {\bf contextual} $IR$ and $UV$ scales. {In general, we learn that in the phase space approach we need to work with a dynamical phase space (because spacetime is dynamical) and thus, dynamical quantum phase space. This gives another reason for a dynamical Born rule, and ``gravitized quantum theory.'' Thus, the vacuum energy problem also leads to the QG=GQ dictionary.}

So what? One might say that we have just re-parameterized the vacuum energy in terms of another, Hubble, scale.
In what follows we present some extra evidence for this approach. In particular, let us repeat the same logic for some {\it effective action} (perhaps, the one that a UV complete theory, like string theory, produces) that leads, in principle, to the masses of elementary particles in the Standard Model. First, let us consider the Higgs boson (following some insights from string theory which relates the mass of the Higgs to the vacuum energy as well as the string mass scale $M_s$
$M_H^2 \sim g_s^2 M_s^2$). One can show~\cite{Berglund:2022qsb, Berglund:2023gur} that the reasoning similar to the one that led us to the see-saw formula for the vacuum energy also leads to a see-saw formula for the Higgs mass $M_H \sim \sqrt{m_{\Lambda} M_P}$.

To proceed with the evaluation of the masses of fermions that obtain their masses through the Higgs mechanism (therefore, all fermions in the Standard Model, except neutrinos), we need to pick the relevant UV and IR scales. The relevant $IR$ scale, we claim, is the {\bf Bjorken-Zeldovich scale (BZ)}~\cite{Bjorken:2013aa}, $M_{BZ}$, which comes from the match of the spacetime and matter entropies (that scale as the volume of space, unlike the spacetime/gravitational entropy that scales as the boundary of a volume):
{\bf $N \sim l^2/\ell_P^2 \sim l^3/l_{BZ}^3$},
so that $l_{BZ}^3 \sim l \ell_P^2$. (Hence, $M_{BZ}^3 \sim M M_P^2\sim (7\,\MeV)^3$, where the UV scale is still $M_P$.)
Note that for neutrinos (which are classically, because of broken parity, massless and thus, have entropy that scales as the spacetime volume) and so, $l^2/\ell_P^2 \sim l^4/l_{\nu}^4 \Rightarrow l_{\nu} \sim l_{\Lambda}$, {\it and the natural mass scale for neutrinos is the dark energy scale!} (From this viewpoint, neutrinos provide a portal between the Standard Model and the dark energy sectors.) 

Then we may repeat the same logic for the Standard Model (SM) fermions:
$
m_f \sim g_s M_s
$
and use the phase-space-like structure of modular spacetime.
The relevant IR scale is --- $M_{BZ}$ and the relevant UV scale is --- the heaviest fermion scale. (We also use SM criticality to relate the
heaviest fermion masses to the Higgs mass~\cite{Froggatt:1995rt}.)
Here the following two expressions seem to be possible: 
$m_f \sim M_{IR} \sqrt{\frac{M_{UV}}{M_{IR}}}
\sim \sqrt{M_{IR} M_{UV}}$,
or
$m_f \sim M_{IR} \sqrt{\frac{M_{IR}}{M_{UV}}}$.

So, starting from a revamped cosmological constant computation we deduced that $m_{\Lambda} \sim \sqrt{M M_P} \sim 10^{-3}\,\eV$, and that result (with some help from a string theoretic formula for the Higgs mass) leads to the mass of the Higgs boson
$m_H \sim \sqrt{m_{\Lambda} M_P}
\sim 125\,\GeV$. Now, we may use the relation between the Higgs mass and the mass of the top quark, provided we assume the Standard Model criticality (that is, by assuming, in accordance with experimental observations, that the Higgs potential apparently has a minimum at the TeV scale and another minimum at the Planck scale)~\cite{Froggatt:1995rt}.
This leads to the top mass $m_t$~\cite{Froggatt:1995rt} (and this reasoning could be extrapolated to deduce the masses of the bottom quark $m_b$ and the tau lepton $m_{\tau}$~\cite{Faraggi:1991be, Faraggi:1996pa}) in terms of $m_H$.

Then, given the top mass, we may write the formula for the mass of the charm quark
$m_c \sim \sqrt{M_{BZ}\, m_t} = M_{BZ} \sqrt{\frac{m_t}{M_{BZ}}}
\sim 1.10~(1.27)\,\GeV$.
Given the mass of the bottom quark, we may write an analogous formula for the strange quark:
$
m_s \sim \sqrt{M_{BZ}\, m_b} =
M_{BZ} \sqrt{\frac{m_b}{M_{BZ}}}
\sim 171~(93.4)\,\MeV.
$
The masses of the up and down quarks are essentially set by the Bjorken-Zeldovich scale, or more precisely, by
$
m_u \sim M_{BZ}^2/m_c \sim
M_{BZ} \sqrt{\frac{M_{BZ}}{m_t}}
\sim 10^{-2}M_{BZ} \sim 10^{-1}~(2.16)\,\MeV,
$
as well as
$
m_d \sim M_{BZ}^2/m_s \sim
M_{BZ} \sqrt{\frac{M_{BZ}}{m_b}}
\sim 10^{-1} M_{BZ} \sim 1~(4.67)\,\MeV.
$
Note that even though these values are not exactly what the chiral perturbation theory suggests, the down quarks is still heavier than the up quark, as it should be.

We may repeat the same logic for the charged leptons, and write the muon mass in terms of the mass of the tau as
$
m_{\mu} \sim \sqrt{M_{BZ}\, m_{\tau}} =
M_{BZ} \sqrt{\frac{m_{\tau}}{M_{BZ}}}
\sim 112~(106)\,\MeV.
$
Similarly, write the electron mass as
$
m_e \sim \frac{M_{BZ}^2} {m_{\mu}} \sim
M_{BZ} \sqrt{\frac{M_{BZ}}{m_{\tau}}}
\sim 464~(511)\,\keV.
$

Finally, we have the following prediction for the neutrino masses. First, following the same logic, we determine the mass of the heaviest neutrino in terms of the Weinberg dimension-5 operator (by using the Higgs mass, already deduced, and the scale of the Standard Model):
$ m_{\nu 3} \sim m_H^2/M_{SM} \sim (10^{-2})$\,\eV.
Then the mass of the muon neutrino follows,
$ 
m_{\nu 2} \sim \sqrt{m_{\Lambda} m_3} \sim (10^{-2.5})$\,\eV,
as well as the mass of the lightest (electron neutrino) in this normal hierarchy (induced by quantum gravity scales, and the scale of the Standard Model)
$
m_{\nu 1} \sim \frac{{m_{\Lambda}}^2}{m_2} \sim (10^{-4})\,\eV.
$   

We may also write the formula for the CKM matrix (quark mixing matrix):
\begin{alignat}9
|V_{cb}| &\sim \frac{M_{BZ}}{\sqrt{m_b\,m_d}}
&&\sim \sqrt{\frac{M_{BZ}}{{m_b}}} \sqrt{\frac{M_{BZ}}{{m_d}}}
&&\sim 0.050 \quad (0.041),&\quad
 (\leadsto&\theta_{23});\\
|V_{td}| &\sim \frac{M_{BZ}}{\sqrt{m_b\,m_s}}
&&\sim \sqrt{\frac{M_{BZ}}{{m_b}}} \sqrt{\frac{M_{BZ}}{{m_s}}}
&&\sim 0.011 \quad (0.008),&\quad
(\leadsto&\theta_{12});\\
|V_{ub}| &\sim \frac{M_{BZ}}{\sqrt{m_b\,m_b}}
&&\sim \sqrt{\frac{M_{BZ}}{{m_b}}} \sqrt{\frac{M_{BZ}}{{m_b}}}
&&\sim 0.002 \quad (0.003),&\quad
 (\leadsto&\theta_{13}).
\end{alignat}

\begin{figure}[h!tb]
$$
\begin{tikzpicture}[xscale=.85,every node/.style={inner sep=0,outer sep=2pt}]
    \path[use as bounding box](0,0)--(16,-5.75);
    \node(CH) at ( 0, 0) {$M_{\sCH}$};
     \path(.1,-.4)node{\footnotesize$10^{-34}\,\eV$};
    \node(Pl) at (16, 0) {$M_P$};
     \path(16.35,-.4)node{\footnotesize$10^{28}\,\eV$};
    \node(ML) at (16*1/2,-1) {$M_\Lambda$};
     \path(16*1/2-1.3,-1.15)node{\footnotesize$10^{-3}\,\eV$};
    \node(SM) at (16*13/14,-1.3) {$M_{SM}$};
    \path(16*13/14+.5,-1.7)node
    {\footnotesize$4.5{\times}10^{23}\,\eV$};
    \node(MH) at (16*3/4,-2) {$\2{M_H^\star}$};
    \node(MZ) at (16*2/3,-2) {$M_{BZ}$};
    \node(mt) at (16*3/4,-4) {$\{\2{m^\star_{t,b,\tau}}\}$};
    \node(mc) at (16*17/24,-5) {$\{m_{c,s,\mu}\}$};
    \node(mu) at (16*5/8,-6) {$\{m_{u,d,e}\}$};
    \node(m3) at (16*4/7,-4) {$m_{\nu_3}$};
    \node(m2) at (16*15/28,-5) {$m_{\nu_2}$};
    \node(m1) at (16*13/28,-6) {$m_{\nu_1}$};
    \draw[thick, ->](CH)--(ML); \draw[thick, ->](Pl)--(ML);
    \draw[thick, ->](ML)--(MH); \draw[thick, ->](Pl)--(MH);
    \draw[thick, ->](ML)--(MZ); \draw[thick, ->](Pl)--(MZ);
    \draw[thick, ->](CH)--(SM); \draw[thick, ->](Pl)--(SM);
    \draw[->](MH)--(mt);
    \draw[->](MZ)--(mc); \draw[->](mt)--(mc);
    \draw[->](MZ)--(mu); \draw[->](mc)--(mu);
    \draw[->](MH)--(m3); \draw[->](SM)--(m3);
    \draw[->](ML)--(m2); \draw[->](m3)--(m2);
    \draw[->](ML)--(m1); \draw[->](m2)--(m1);
    \color{purple}
    \node(Vcb) at (16*1/48+14,-6) {$V_{cb}$};
     \path(16*1/48+14.95,-6)node{\footnotesize($0.050$)};
    \node(Vtd) at (16*3/48+14,-5) {$V_{td}$};
     \path(16*3/48+14.95,-5)node{\footnotesize($0.011$)};
    \node(Vub) at (16*4/48+14,-4) {$V_{ub}$};
     \path(16*4/48+14.4,-3.6)node{\footnotesize($0.002$)};
    \node(Um3) at (16*1/56+2,-6) {$U_{\mu3}$};
     \path(16*1/56+1.1,-6)node{\footnotesize($0.50$)};
    \node(Ut1) at (16*3/56+2,-5) {$U_{\tau1}$};
     \path(16*3/56+1.1,-5)node{\footnotesize($0.13$)};
    \node(Ue3) at (16*4/56+2,-4) {$U_{e3}$};
     \path(16*4/56+1.1,-4)node{\footnotesize($0.06$)};
    \draw[->](MZ)--(Vcb); \draw[->](mt)--(Vcb); \draw[->](mu)--(Vcb);
    \draw[->](MZ)--(Vtd); \draw[->](mt)--(Vtd); \draw[->](mc)--(Vtd);
    \draw[->](MZ)--(Vub); \draw[double, ->](mt)--(Vub);
    \draw[->](ML)--(Um3); \draw[->](m3)--(Um3); \draw[->](m1)--(Um3);
    \draw[->](ML)--(Ut1); \draw[->](m3)--(Ut1); \draw[->](m2)--(Ut1);
    \draw[->](ML)--(Ue3); \draw[double, ->](m3)--(Ue3);
\end{tikzpicture}
$$
\caption{\small\baselineskip=13pt
A schematic depiction of the iteratively generated mass-scales in Table~\ref{t:Masses}, their horizontal position indicating their magnitude on a logarithmic scale. Masses indicated by ``$\scriptstyle\star$'' involve additional numerical parameters; see Table~\ref{t:Masses} and text. For the mixing elements,
 $\color{purple}V_{ij}$ and $\color{purple}U_{ij}$ separately, their relative horizontal positions indicate their $\log_b({\cdots})$ values, with the base $b=M_{\sCH}/M_P$.}
 \label{f:Masses}
\end{figure}
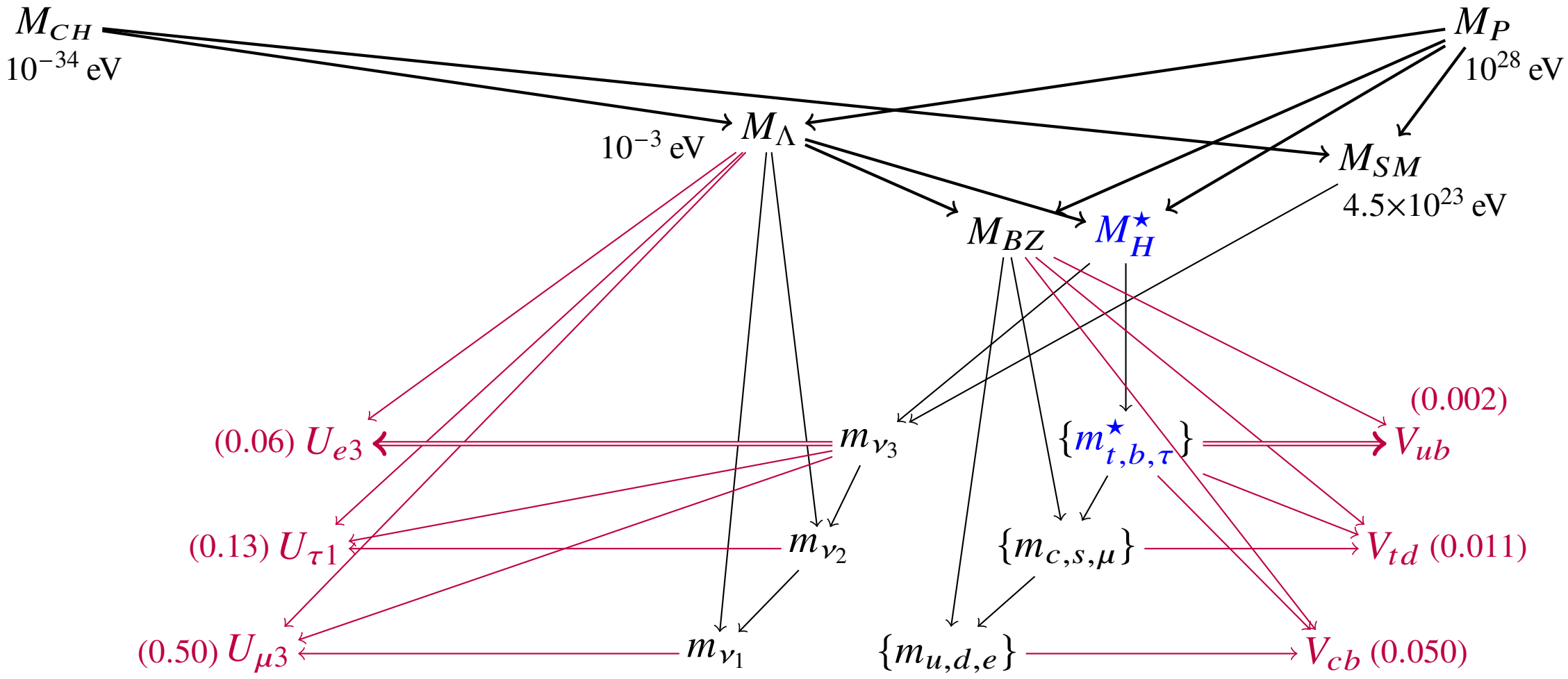

The PMNS (neutrino mixing matrix) has the same form as the CKM upon the replacement $M_{BZ} \to m_{\Lambda}$, but the numerical values are completely different:
\begin{alignat}9
|U_{\mu 3}| &\sim \frac{m_{\Lambda}}{\sqrt{m_3 m_1}} 
&&\sim \sqrt{\frac{m_{\Lambda}}{{m_3}}} \sqrt{\frac{m_{\Lambda}}{{m_1}}}
&&\sim 0.50, \quad (0.63);\\
|U_{\tau 1}| &\sim \frac{m_{\Lambda}}{\sqrt{m_3 m_2}} 
&&\sim \sqrt{\frac{m_{\Lambda}}{{m_3}}} \sqrt{\frac{m_{\Lambda}}{{m_2}}}
&&\sim 0.13, \quad (0.26);\\
|U_{e3}| &\sim \frac{m_{\Lambda}}{\sqrt{m_3 m_3}} 
&&\sim \sqrt{\frac{m_{\Lambda}}{{m_3}}} \sqrt{\frac{m_{\Lambda}}{{m_3}}}
&&\sim 0.06, \quad (0.14).
\end{alignat}
The full summary of so-obtained estimates is listed in Table~\ref{t:Masses},
\begin{table}[h!tb]
\caption{\small\baselineskip=13pt 
The iterative estimation~\cite{Berglund:2023gur} of the Standard Model mass hierarchy filigree, rewritten in terms of the cosmological horizon scale $M_{\sCH}$ all given in (3+1-dimensional) Planck units $M_P$. (Note that the Yukawa couplings in the table in principle originate from the criticality of the Standard Model as discussed in the text.)
We thank Per Berglund for conversations on this topic.}
\setbox9\hbox{\tiny\cite{Abel:2021tyt}}
\setbox8\hbox{\footnotesize\cite{rPDG22}}
\setbox7\hbox{\footnotesize\cite{Bjorken:2013aa}}
\setbox6\hbox{\footnotesize\cite{Esteban:2020aa}}
\setbox5\hbox{\footnotesize\cite{Berglund:2023gur}}
\centering
$
\begin{array}{@{}r@{~}l@{~}l@{~}l@{~}l@{}}
 \multicolumn2l{\textbf{Observable}} 
 &\textbf{Reduced $M_{\sCH},M_P$-Dependence} 
 &\textbf{Estimate} &\textbf{Value}~\copy8 \\[-1pt]
\toprule\noalign{\vglue-1pt}
M_\Lambda
 &\simeq\sqrt{M\,M_P}
 &=M_{\sCH}^{1/2}\,M_P^{1/2}
 &\sim1.1{\times}10^{-3}\,\eV \\[2pt]
M_H
 &\overset{\!\!\copy9}{=}
        \2{\xX}\, \sqrt{M_\Lambda\,M_P}
 &\simeq M_{\sCH}^{1/4}\,M_P^{3/4}\,\2{\xX}
 &\sim125\,\GeV \\[2pt]
M_{BZ}
 &\sim \sqrt[3]{(M_\Lambda/2\pi)^2\,M_P}
 &\simeq M_{\sCH}^{1/3}\,M_P^{2/3}\,(2\pi)^{-\frac23}
 &\sim7.2\,\MeV\\
M_{SM}
 &\text{(see text)}
 &\define M_{\sCH}^{1/14} M_P^{13/14}
 &\sim4.5{\times}10^{14}\,\GeV\\
\midrule[.6pt]\noalign{\vglue-1pt}
m_t
 &=\2{Y_t}\,M_H
 &\simeq M_{\sCH}^{1/4}\,M_P^{3/4}\,\2{Y_t\,\xX}
 &\sim175\,\GeV &(173\,\GeV)\\[2pt]
m_c
 &\sim\sqrt{M_{BZ}\,\2{m_t}}
 &\simeq M_{\sCH}^{7/24}\,M_P^{17/24}\sqrt{\2{Y_t\,\xX}}/(2\pi)^{1/3}
 &\sim1.13\,\GeV &(1.27\,\GeV) \\[2pt]
m_u
 &\sim M_{BZ}^2/m_c
 &\simeq M_{\sCH}^{3/8}\,M_P^{5/8}\big/2\pi\sqrt{\2{Y_t\,\xX}}
 &\sim46.4\,\keV &(2.16\,\MeV)\\[2pt]
m_b
 &=\2{Y_b}\,M_H
 &\simeq M_{\sCH}^{1/4}\,M_P^{3/4}\,\2{Y_b\,\xX}
 &\sim4.18\,\GeV &(4.18\,\GeV) \\[2pt]
m_s
 &\sim\sqrt{M_{BZ}\,m_b}
 &\simeq M_{\sCH}^{7/24}\,M_P^{17/24}\sqrt{\2{Y_b\,\xX}}/(2\pi)^{1/3}
 &\sim174\,\MeV  &(93.4\,\MeV)\\[2pt]
m_d
 &\sim M_{BZ}^2/m_s
 &\simeq M_{\sCH}^{3/8}\,M_P^{5/8}\big/2\pi\sqrt{\2{Y_b\,\xX}}
 &\sim301\,\keV &(4.67\,\MeV)\\[2pt]
m_\tau
 &=\2{Y_\tau}\,M_H
 &\simeq M_{\sCH}^{1/4}\,M_P^{3/4}\,\2{Y_\tau\,\xX}
 &\sim1.75\,\GeV &(1.78\,\GeV) \\[2pt]
m_\mu
 &\sim\sqrt{M_{BZ}\,m_\tau}
 &\simeq M_{\sCH}^{7/24}\,M_P^{17/24}\sqrt{\2{Y_\tau\,\xX}}/(2\pi)^{1/3}
 &\sim113\,\MeV &(106\,\MeV) \\[2pt]
m_e
 &\sim M_{BZ}^2/m_\mu
 &\simeq M_{\sCH}^{3/8}\,M_P^{5/8}\big/2\pi\sqrt{\2{Y_\tau\,\xX}}
 &\sim464\,\keV &(511\,\keV)\\
\midrule[.2pt]\noalign{\vglue-1pt}
m_{\nu3}
 &\sim M_H^2/M_{SM}
 &\simeq M_{\sCH}^{3/7}\,M_P^{4/7}\,\2{\xX^2}
 &\sim3.5{\times}10^{-2}\,\eV & (<.8\,\eV)\\[2pt]
m_{\nu2}
 &\sim \sqrt{M_\Lambda\,m_3}
 &\simeq M_{\sCH}^{13/28}\,M_P^{15/28}\,\2{\xX}
 &\sim6.2{\times}10^{-3}\,\eV & (<.8\,\eV)\\[2pt]
m_{\nu1}
 &\sim M_\Lambda^2/m_2
 &\simeq M_{\sCH}^{15/28}\,M_P^{13/28}\big/\2{\xX}
 &\sim2.0{\times}10^{-4}\,\eV & (<.8\,\eV)\\
\midrule[.6pt]\noalign{\vglue-1pt}
|V_{cb}|
 &\sim\frac{M_{BZ}}{\sqrt{m_b m_d}}\approx0.050^\dag
 &\simeq(M_{\sCH}/M_P)^{1/48}\big/(2\pi)^{1/6}(\2{Y_b\,\xX})^{1/4}
 &\sim 0.204 &(0.041)~\copy7\\
|V_{td}|
 &\sim\frac{M_{BZ}}{\sqrt{m_b m_s}}\approx0.011^\dag
 &\simeq(M_{\sCH}/M_P)^{3/48}\big/\sqrt{2\pi}(\2{Y_b\,\xX})^{3/4}
 &\sim 0.008 &(0.008)~\copy7\\
|V_{ub}|
 &\sim\frac{M_{BZ}}{\sqrt{m_b m_b}}\approx0.002^\dag
 &\simeq(M_{\sCH}/M_P)^{4/48}\big/(2\pi)^{2/3}(\2{Y_b\,\xX})
 &\sim 0.002 &(0.003)~\copy7\\[-1pt]
\midrule[.2pt]\noalign{\vglue-1pt}
|U_{\mu3}|
 &\sim\frac{M_\Lambda}{\sqrt{m_3 m_1}}\approx0.50^\dag
 &\simeq(M_{\sCH}/M_P)^{1/56}\big/\2{\xX}^{1/2}
 &\sim 0.422 &(0.63)~\copy6\\
|U_{\tau1}|
 &\sim\frac{M_\Lambda}{\sqrt{m_3 m_2}}\approx0.13^\dag
 &\simeq(M_{\sCH}/M_P)^{3/56}\big/\2{\xX}^{3/2}
 &\sim 0.075 &(0.26)~\copy6\\
|U_{e3}|
 &\sim\frac{M_\Lambda}{\sqrt{m_3 m_3}}\approx0.06^\dag
 &\simeq(M_{\sCH}/M_P)^{4/56}\big/\2{\xX}^2
 &\sim 0.032 &(0.14)~\copy6\\
\bottomrule\noalign{\vglue1pt}
\multicolumn5l{\text{\color{blue}\footnotesize
$^\star$\,$\xX\define\sqrt{\tfrac{|\vev\cX|}{8\pi^2}}\!\approx3.41{\times}10^{-2}$~\cite{Abel:2021tyt},~~ 
 $Y_t\approx7/5$,~~
 $Y_b\approx1/30=Y_t/42$~~ and~~
 $Y_\tau\approx1/70\approx Y_t/100$}}\\ 
\multicolumn5l{\text{\footnotesize
$^\dag$\,These evaluations use~\copy8-quark masses and a slightly higher estimate $M_{SM}\sim10^{15}\,\GeV$~\copy5.}}
\end{array}
$
\label{t:Masses}
\end{table}
its cohesion and correlation visualized in Figure~\ref{f:Masses}.

{Is this a coincidence? We have 20 fundamental parameters as well as the Standard Model scale all written in terms of the Hubble and Planck scales~\cite{Minic:2023oty, Berglund:2023gur, Hubsch:2024agh}. Is this a pipe dream or reality?}

\subsection{Phase-Space Cardinality and the Vacuum Energy and Hierarchy Problems}
\label{s:PSC+}
In order to understand our discussion of the cosmological constant (cc) as well as the above formulae for the fundamental parameters in the Standard Model, we turn to a more precise calculation of the vacuum energy and the concept of Cardinal Renormalization~\cite{Freidel:2026wyx} related to the evaluation of the one-loop effective action of a simple scalar field. Both the CC problem (``Why is the Universe not of the Planck size'') and the hierarchy problem (that is, the question ``why is the Higgs mass not the Planck mass?'') can be understood in more detail by
considering the following regulated one-loop effective action~\cite{Freidel:2026wyx}
\be \label{Gamma1} 
\Gamma_1 := \frac12 \Tr \ln[\mu^{-2}(\Delta + m^2)]
= \frac12 \int_0^{\infty} \frac{\rd\tau}{ \tau} Z(m;\tau),
\ee 
where $\Delta =-\hbar^2g^{ab} \pa_a\pa_b$ and indices are contracted with the Euclidean metric and $\tau$ is the Schwinger parameter. The partition function is 
\be \label{partf}
Z(m;\tau):= \Tr\left( e^{-\mu^2\tau }- e^{-m^2 \tau} e^{-\tau \Delta} \right).
\ee
The logarithm \emph{must} be dimensionless, and we need a mass scale $\mu$ to define the trace and to cancel out the potential UV (small $\tau$) divergence of the Schwinger integral. For massive theories one can take $\mu = m$, where $m$ is much larger of the vacuum energy (dark energy) scale.
{In general we have $\mu^2 = m^2 +\epsilon^2$~\cite{Freidel:2026wyx}}, which is, as we will see bellow, suggestive of the dispersion relation found in the realizations of Born geometry~\cite{Freidel:2013zga}, discovered in the context of the metastring~\cite{Freidel:2015pka} and its zero modes, the metaparticles~\cite{Freidel:2018apz}, and characteristic of the geometry of quantum theory formulated in terms of modular variables~\cite{Freidel:2016pls}. Here $\epsilon$ is a certain reference scale that can be related to the vacuum energy scale in equilibrium. 
Thus, our formalism can be extended to massless particles as well, and also, something interesting happens when the mass of the particle is of the order of the dark energy scale, which, as we have already discussed, is the case of neutrinos.

Phase space quantization implies that the trace of a quantum observable acting on the one-particle Hilbert space, which is obtained by quantization of a phase space function $\hat{F}= F(\hat{q}, \hat{p})$,  can be written as a phase space integral. This integral can be decomposed into a sum of phase space cells of volume $(2\pi \hbar)^d$. 
It is convenient to introduce 
dimensionless coordinates $x=q/\sqrt{2\pi}\ell_P$ and $\tilde{x}= p/\sqrt{2\pi}m_P$ where 
$\ell_P= \sqrt{\hbar G/c^3}$ and $m_p=\sqrt{\hbar c/G}$ are the Planck length and mass respectively.  We then have that 
\begin{equation}
\Tr\left(\hat{F}\right) = \int \frac{\rd^d p\, \rd^d q }{(2\pi\hbar)^d} F(q,p) ~=\!\!\! 
 \sum_{(k,\tilde{k}) \in \mathbb{Z}^{2d}} \int_{C(k,\tilde{k})} \frac{\rd^d p\, \rd^d q }{(2\pi\hbar)^d} \,F(q,p),
\end{equation} 
where the collection of $C(k,\tilde{k})$ tiles $\mathbb{R}^{2d}$ and each cell is of symplectic volume $(2\pi \hbar)^d$. 
The cardinal regularization simply restricts the sum over $(k,\tilde{k})$ which represents the phase space cells to be over only a finite number, $\mathcal{N}$, of phase space cells. 
The $\mathcal{N}$-regulated integral is 
\begin{align}
\Tr_{\mathcal{N}}\left(\hat{F}\right) &=  
 \int_{ \widetilde{M}\times M } \rd^d p\; \rd^d q \,F(q, p),  
\end{align} 
where $M$  is a spacetime manifold of  volume
$\mathcal{V}$  
while $\widetilde{M}$ is the energy-momentum space of volume 
$\widetilde{\mathcal{V}}$. And these volumes are such that 
\be \label{CardR}
\frac{\mathcal{V}\widetilde{\mathcal{V}}}{(2\pi \hbar)^d} = \mathcal{N}.
 \ee

There is here a very deep connection to the spectral counting and the famous Weyl law, as discussed in detail in~\cite{Freidel:2026wyx}.
To compute the one-loop effective action we assume that the Euclidean spacetime here is a compact Riemannian manifold $M$, which we take to be a four-sphere $S^4_R$ of radius $L$,  being a Euclideanization of the static patch of dS space.
We also choose the momentum space geometry $P$ to be a 4-dimensional ball $B_4$ of radius $\tilde{L}$. The cardinal regularization implies that 
\be 
\mathcal{V}_{S_4}= \frac{8\pi^2 L^2}{3}, \qquad 
\widetilde{\mathcal{V}}_{B_4} = \frac{\pi^2 \tilde L^4}{2}, \qquad  
L^4 \tL^4 = 12 \mathcal{N} \hbar^4.
\ee 
Writing the trace explicitly in \eqref{Gamma1} we obtain
\begin{align}\label{Gamma2}
\Gamma_1
&=\frac12\int_0^{\infty}\frac{\rd\tau}{\tau}
\int_{M\times\tilde M}\frac{ \rd\nu_q\,\rd^4p }{(2\pi\hbar)^4}\,
 e^{-m^2\tau}
\left[e^{-\varepsilon^2\tau}-e^{-p^2\tau}\right]
\nonumber\\
&=\frac{\mathcal N}{2}\int_0^{\infty}\frac{\rd\tau}{\tau}
\int_{\tilde M}\frac{\rd\nu_p}{\tilde{\mathcal V}}\,
 e^{-m^2\tau}
\left[e^{-\varepsilon^2\tau}-e^{-p^2\tau}\right],
\end{align}
where use the momentum representation of the heat kernel, $p^2 = \delta^{ab} p_a p_b$, 
and the phase space integration is over the finite volume phase space $M\times \widetilde{M}$, $\mathcal{V}$ and $\widetilde{\mathcal{V}}$ represent the volumes of $M$ and $\widetilde{M}$, respectively. 
One obtains  
\begin{align}
\label{Gammaex}
\Gamma_1=
\frac{\mathcal N}{2}
\left[
\ln\left(\frac{\tL^2+m^2}{\varepsilon^2+m^2}\right)
-\frac12
+\frac{m^2}{\tL^2}
-\frac{m^4}{\tL^4}
\ln\left(\frac{\tL^2+m^2}{m^2}\right)
\right].
\end{align}
The quantity $\frac1{\mathcal{N}}\Gamma_1$ denotes a reduced one-loop effective action which is extensive in the cardinality $\mathcal N$. One could also think of this expression as a {spectral density}, namely the energy density per unit element of energy-momentum, a dimensionless number that counts the number  of states per unit phase space  cell. 
Note that, at fixed $\mathcal N$ there are no quartic or quadratic growth when $\tL\to\infty$. In this limit the spacetime volume decreases according to \eqref{CardR}. For fixed cardinality the dependence is purely logarithmic. This is the key property underlying the mechanism for the resolution of the cosmological constant and hierarchy problems, from the point of view of Cardinal Renormalization.
    
In Effective Field Theory (EFT) we get for the one-loop effective action/vacuum energy ($\rho$), for
large $\tL$
\begin{equation}
\rho^{(1)}_{\tL}(m)
=
\frac{1}{64\pi^2}\left[
{\tL}^4\ln({\tL}^2/\epsilon^2)
-\frac{{\tL}^4}{2}
+2m^2{\tL}^2
-m^4\ln\!\left(\frac{{\tL}^2}{m^2}\right)
\right]
+\mathcal{O}(1).
\label{eq:V1_cutoff_expand}
\end{equation}
The quartic and quadratic terms are the familiar power sensitivities of vacuum energy (and the mass of the scalar field) to UV physics
in a cutoff/Wilsonian picture.
Now we see where the EFT encounters its troubles with the quartic divergence of the vacuum energy and the quadratic divergence associated with the Higgs mass and the hierarchy problem. Instead our $\mathcal{N}$, one has the troublesome $\tL^4$ scaling, which is the cause for the quartic divergence for the cosmological constant and the quadratic divergence of the Higgs mass renormalization $\delta m^2 = \frac{\pa V^{(1)}}{\pa m^2}$.
The EFT expression  is directly connected to cardinal regularization as
\begin{equation}
\frac{V_{S^4}\tL^4}{64 \pi^2} =\frac{8\pi^2}{3} \frac{L^4\tL^4}{64 \pi^2} = \frac{L^4\tL^4}{24}\to \frac{\mathcal{N}}{2}.
\end{equation}
and after the substraction of the energy for $\tL=0$.
Note that if one follows the above logic one also arrives at the new concept of {\bf ``Cardinal Renormalization Group.''}
The cardinal Renormalization group (CRG) means running of the momentum scale at fixed number of degrees of freedom $N$ which is \emph{different} than running of the momentum scale at fixed spacetime volume. 
In particular, let the effective action be regarded as a function $\Gamma(\mathcal N,\tilde{L})$. At fixed spacetime volume the Weyl relation implies, in four dimensions,
\be
\left.\tilde{L}\frac{\rd\mathcal N}{\rd\tilde{L}}\right|_{\mathcal V}
=
4\mathcal N.
\label{eq:Nscaling}
\ee
Therefore the scale derivative at fixed spacetime volume is
\be
\left.\tilde{L}\frac{\rd\Gamma}{\rd\tilde{L}}\right|_{\mathcal V}
=
\left.\tilde{L}\pa_{\tilde{L}}\Gamma\right|_{\mathcal N}
+
4\mathcal N\,\pa_{\mathcal N}\Gamma.
\label{eq:fixedVvariation}
\ee
By contrast, the scale variation at fixed cardinality is simply
\be
\left.\tilde{L}\frac{\rd\Gamma}{\rd\tilde{L}}\right|_{\mathcal N}
=
\left.\tilde{L}\pa_{\tilde{L}}\Gamma\right|_{\mathcal N}.
\label{eq:fixedNvariation}
\ee
Equations~\eqref{eq:fixedVvariation} and \eqref{eq:fixedNvariation} make precise the distinction: the same parameter $\tilde{L}$ can be varied in two inequivalent ways: at fixed background volume, in which case the cardinality changes, or at fixed cardinality, in which case the spacetime and momentum-space parts of the accessible region change together.

\subsubsection{General Relativity (GR) = Cardinal Renormalization Group (RG)}
The concept of Cardinal RG addresses the fundamental drawback of the Wilsonian RG, in which the background independence of general relativity is explicitly broken by any cut-off scheme. In order to remedy that problem, we introduced the phase space cardinality in~\cite{Freidel:2026wyx} in which instead of separately
prescribing an infrared spacetime size and an ultraviolet momentum threshold, we restrict the quantum
theory to the {accessible part of phase space} and characterize the size of this region by a
dimensionless number $\mathcal N$, which we call its {cardinality} $\mathcal N$. 
Likewise, instead of the separation between ultraviolet (UV) and infrared (IR) physics characteristic of the Wilsonian RG approach which is enormously successful when the spacetime geometry can be treated as an external classical background, we take into account the fact that the presence of dynamical gravity makes the situation conceptually different. The IR geometry is itself dynamical and reacts back to the energy carried by quantum fields, which raises the question whether the UV scale characterizing the quantum theory and the IR scale characterizing the geometry should be specified independently. (This is another example of the effect of gravitational back-reaction already pointed out in the analysis of quantum measurement in the presence of gravity.) The cosmological constant problem is the most direct manifestation of this tension: the vacuum contribution is computed as if the UV sector was independent of the size and geometry of spacetime, while the result is then used as a source for this same geometry. The hierarchy problem has a similar UV sensitivity, although it is usually discussed as a separate question, but as shown in~\cite{Freidel:2026wyx}, it is related to the cosmological constant by a careful analysis of the one-loop effective action as well as the relation between phase-space cardinality and spectral counting. The most important consequence of this line of thought is the relation between Cardinal RG and general relativity, as we now proceed to summarize following~\cite{Freidel:2026wyx}.

In Euclidean Quantum gravity the path integral weight is given by $e^{-\Gamma_0}$ where 
$\Gamma_0=S_E/\hbar $ is the normalized Euclidean Einstein action  given in $d=4$ by~\cite{Freidel:2026wyx}
\begin{align}\label{classactionx}
\Gamma_{0}(L) &= \frac1{16\pi \hbar G}  \int\sqrt{g}\,\rd^4 x~ (2\Lambda - \mathcal{R}(g)) 
=\frac{\pi}{ \hbar G} \left(  \frac{ \Lambda}{3 }  L^4 - { 2 L^2} \right) .
\end{align} 
Recall the relation between the size of the phase space and the number of elementary cells
$L^4\tL^4= 12 \mathcal{N} \hbar^4.$
Since the physical system is fixed, the number $\mathcal{N}$ is fixed as well, and therefore for a given system there is a one-to- one relation between the geometry of spacetime, described by $L$ and the size of momentum space, given by $\tL$. As a result the Einstein field equation, denoted by GR and given by variation of the action with respect to $L$, are equivalent to the ``renormalization group equation,'' denoted by RG, enforcing the stability of the system under variation of $\tL$.
In principle, there is an important distinction to be made between the cardinality $\mathcal N$ and the Gibbons-Hawking entropy, and the associated cardinality ${\mathcal N}_{G}$, which is discussed in detail in~\cite{Freidel:2026wyx}, in which the role of entropy bounds as well as that of thermodynamic stability is discussed very precisely, but in what follows, for simplicity, we will sometime equate the two and write expressions that are only the function of $\mathcal N$. For a more complete and detailed presentation the reader should consult~\cite{Freidel:2026wyx}.
    
Using these insights we rewrite 
\be \label{classaction}
\Gamma^{0}(\tL)
= \frac{4 \pi  }{ \hbar G}\left(
\frac{ \Lambda }{ 3}  \frac{ 3 \mathcal{N}}{\tL^4} -  \frac{ \sqrt{3\mathcal{ N}}}{  \tL^2}
\right)
= 12 \pi \mathcal{ N}   \left(
 \frac{m^2_P m^2_c}{\tL^4} -2 \frac{1}{\sqrt{12 \mathcal{N}}}  \frac{  m^2_P }{  \tL^2}
\right),
\ee 
where we have introduced the Planck mass $ m^2_P= \frac{\hbar c}{G}$ and the cosmological mass $m_c$ is dual to the cosmological scale, $\ell_c= \sqrt{3/\Lambda}$ (previously called $l$); to within $O(1)$ numerical factors, these are the same scales they appear in Table~\ref{t:Masses} and in~\eqref{e:dSmetric},  respectively.
The gravitational entropy is  the Gibbons-Hawking (GH)  entropy $S_{GH}$ is defined to be \emph{minus} the \emph{on-shell} evaluation of the Euclidean action 
$S_{GH}=-\Gamma^{(0)}(\tL)$. We find 
$
S_{GH} = 
\frac{\pi m_P^2 }{ m^2_{\text{c}}} 
\quad \mathrm{or}\quad S_{GH}=0.
$
where $m^2_P=\hbar/G$ is the Planck mass squared.
It is clear that the dominant contribution is the one for which $\tL^2$ is finite. In this case the solution is $\tL=\epsilon_G^2$ where 
\be 
\epsilon_G^2 =    \sqrt{12\mathcal{N}} m^2_{\text{c}}.
\ee 
The value of the gravitational entropy at the cosmological horizon radius is the usual holographic prescription, 
\be 
S_{GH} = \frac{A_{\text{c}}}{4 \hbar G},
\ee
where $A_{\text{c}}$ is the area of the cosmological horizon.
As already mentioned the general relation between the gravitational entropy $S_{\text{GH}}$ and the physical entropy $S_{\text{Phys}}$ associated with the phase space cardinality $\mathcal N$ is presented in~\cite{Freidel:2026wyx}. For the purposes of this lecture we may use the simple picture presented earlier according to which the physical entropy in phase space is given by the base $2$ log of the Hilbert space dimension, hence  simply given by 
$
S_{\text{Phys}} = \mathcal {N},
$
where we used that we have $2$ degrees of freedom per cell.
The holographic identity $S_{\text{GH}}=S_{\text{Phys}}$ naively imposes that $\mathcal{N}$ (when equal to $\mathcal N_G$) is determined by the ratio of UV and IR scale 
\be \label{UVIR}
\mathcal N_G = \pi \frac{ m^2_P}{m^2_{\text{c}}},
\ee 
which shows that the universe is large simply to accommodate the high number of states. A more careful treatment is given in~\cite{Freidel:2026wyx}. 
This in turn, implies that the classical momentum scale that follows from the RG equation is given UV cut-off is given by the geometrical mean value of the IR and UV scale  
\be 
\epsilon_G^2= 
\sqrt{12 \pi}\,   m_P m_{\text{c}}.
\ee
This expression signals the presence of a UV/IR mixing in the RG=GR correspondence and it is consistent with our previous result summarized in Section~\ref{s:GQ,PSO}.
The square root behavior of $\epsilon_G \sim \sqrt{ m_P m_{\text{c}}}$ is typical of a fundamental, constituent (atomic) picture, also characteristic of Brownian motion.  

One can show that this value of vacuum energy is radiatively stable by analyzing 
the effective action $\Gamma(\tL) = \Gamma_0 + \Gamma_1 $  that includes the one-loop contribution
\begin{align}\label{totalactionxx}
\Gamma(\tL) 
&=    \mathcal{N}\left[
 \frac{  \epsilon_G^4}{\tL^4} -2 \sqrt{\frac{\mathcal N_G}{\mathcal N}} \frac{\epsilon_G^2}{  \tL^2}
+ \frac12 \ln\left(\frac{\tL^2+m^2}{\mu^2+m^2}\right) 
- 
 \frac14 + \frac{m^2}{2\tL^2} - \frac{m^4}{2\tL^4} \ln\left(\frac{\tL^2+m^2  }{m^2}\right) 
 \right].
\end{align} 
For an exhaustive discussion of radiative stability of the vacuum energy that follows from this one-loop effective action the reader should consult~\cite{Freidel:2026wyx}.
In particular, one finds the following relation (whose exact form we omit here, as it can be found in~\cite{Freidel:2026wyx})
\begin{equation}
 \Lambda_{\rm eff} \sim
 \frac{1}
 {\sqrt{\mathcal N}}.\,
 \label{eq:VII_Lambda_vacuum_scale}
\end{equation}
Here the effective cosmological constant the effective
cosmological constant is defined by the curvature of the
quantum-corrected de Sitter geometry,
$\Lambda_{\rm eff}=3/L_*^2$.
One can also demonstrate the following (which is one of the most important results of~\cite{Freidel:2026wyx})
\begin{equation}
\Lambda_{\rm eff} S_{\rm GH}(L_\star)
=\Lambda\mathcal N_G
=\frac{3\pi}{\hbar G}.
\end{equation}

The same claim about the one-loop radiative stability is true for the Higgs mass. The one-loop contribution to the mass of the ``Higgs particle'' (represented by a simple scalar field $\phi$) can be evaluated from the effective action, in the case of the coupling $L_{\rm int} =\frac12\lambda \phi^2\, \psi^2$, where, for simplicity, both $\phi$ and $\psi$ fields are assumed to be real. Integrating over $\psi$ in the path integral one obtains the one-loop effective action for the field $\phi$. One can show that the one-loop correction to the Higgs mass is~\cite{Freidel:2026wyx}
\begin{equation}
 0<\delta M_H^2<
 \frac{\lambda}{8\pi^2}\epsilon_G^2.
\end{equation}
Since $\epsilon_G \simeq9.4\times10^{-3}$\,\eV, the correction is negligible when compared
to the observed Higgs mass squared.

{One can also present an intuitive argument regarding the Higgs mass that is based on the simple observation that if one would repeat the argument for the value of the cosmological constant in the case of the Higgs fields, the minimum of whose potential determines the vacuum ($v$) of the matter sector, one would have to work with some vacuum energy scales $L_v \sim \epsilon_G^{-1}$ and 
$L^*_v$ so that the volume of the phase space is $( L_v L^*_v )^4 \sim \mathcal N_v.$ 
But what could that $\mathcal N_v$ be in terms of the 
fixed cardinal number $\mathcal N$ (equal to $\mathcal N_G \sim l_c^2/\ell_P^2$ )?
The simple observation is that the Weyl formula for spectral counting~\cite{Freidel:2026wyx} tells us that its leading term is proportional to $\mathcal N$ and 
its sub-leading to $\sqrt{\mathcal N}$, and the EFT one-loop action contains the mass of the scalar field
(toy Higgs) in the quadratically divergent term, which precisely corresponds to the 
sub-leading term in the Weyl formula. 
So, $\mathcal N_v \sim \sqrt{\mathcal N} \sim \sqrt{\mathcal N_G}\sim l_c/\ell_P$, and so $\mathcal N_v \sim l_c/\ell_P$
or $\mathcal N_v \sim (l_c \ell_P)/\ell_P^2$. However, we have shown that $L_v^2 \sim l_c \ell_P$ ($l_c$ being the cosmic horizon scale and $\ell_P$ the Planck length).
Thus, we find (from $( L_v L^*_v )^4 \sim \mathcal N_v$) that ${L^*_v}^2 \sim 1/( L_v \ell_P)$,
which matches the scale of the observed Higgs mass $m_H \sim \sqrt{ \epsilon_G m_p}$.
Note that in this argument we have extended the entropic meaning of $\mathcal N$ that is the leading term in the spectral formula to the sub-leading term $\sqrt{\mathcal N}$ and we have provided an answer to the question
``what is the entropic (universal) meaning of $\sqrt{\mathcal N}$?'' by relating $\sqrt{N}$ to the Higgs mass $m_H$, in analogy with the established relation between the vacuum energy, or cosmological constant, and $\cN$. Of course, this is only an intuitive argument, and we do not want to claim it to be on the same footing as our calculation of the cosmological constant.
It is interesting in this connection that the observed Higgs mass lies close to the region of
Standard Model near-criticality~\cite{Froggatt:1995rt}.
We do not use this observation in our argument, but it may be another indication that the Higgs
sector is sensitive to physics relating very different scales.}

Another important result is that conventional QFT emerges by considering a
correlated limit in which gravity decouples and the background becomes flat,
while the momentum scale governing the matter loop cutoff stays finite. This can be achieved by taking the double scaling  limit
$G \to 0,\Lambda\to0$ that keeps  ratios $\Lambda/G$ and $\mathcal{N}/\mathcal{N}_G$ fixed. 
Note that in conventional QFT, defined with a cutoff, the cutoff scale is prescribed independently of any physical parameters and can be chosen to be arbitrarily large.  In our treatment this scale emerges from the expression for the vacuum energy in the flat space $\Lambda \to 0$ 
and non-gravitational limit $G \to 0$ (as illustrated by the relation between the volume of energy-momentum space $\tilde{L}^4$ and the vacuum energy $\Lambda/G$: $\tilde{L}^4 \sim \Lambda/G$).
Another important point is that the ratio of the Wilsonian cut-off 
and the reference RG scale 
is given in terms of the ratio of the cardinal $\mathcal N$ and the gravitational entropy $\mathcal N_{G}$ associated with the cosmological horizon. This suggests that quantum field theory (even in curved spacetime) should be defined, in terms of gravitational (and quantum gravitational) data, in a fully covariant and background independent manner.

Note that cardinal regularization can be extended to curved spaces (where it can be shown that curvature corrections to the above computations are sub-leading), and to gauge invariant theories, like the Standard Model. The mixing of UV and IR scales
that is in apparent contradiction with the EFT approach to the already observed low energy physics, is only apparent because the gravitational entropic correction needed for the computation of the vacuum energy and the explanation of the hierarchy problem, that is encapsulated in the cardinal number, can be subtracted from a local EFT contribution, thereby making the cardinal number contextual of the local physics under consideration. 
It is this approach with the contextual cardinal number that should lend real credibility to the already quoted expressions for the masses of elementary particles, with various 
{IR and UV scales quoted in Section~\ref{s:CC-MEP}.}\footnote{Related work was presented in~\cite{Becker:2020mjl,Ferrero:2025ugd, Branchina:2025hen}.}

The linchpin in the whole story is the vacuum energy problem: from the QFT side (UV) it is quartically divergent and from the GR side (IR) it is the measured cosmological constant over the Newton gravitational constant. Inspired by our previous work~\cite{Freidel:2022ryr, Freidel:2023ytq}, in this paper we have linked the two sides with the cardinal number $\mathcal N$. 
The $\mathcal N$ is well defined by spectral counting~\cite{Freidel:2026wyx}, and it represents the volume of phase space. Of what? As the computation of the QFT one-loop effective action shows, it is the phase space of a scalar quantum field defined by the spacetime extent and the energy momentum extent in the relevant measure that appears in the expression of the relevant one-loop effective action. The extent of the energy momentum figures in the quartic vacuum energy divergence, which in our computation is transmuted into $\mathcal N$. And this provides a dictionary that translates between our computation and the QFT result. This QFT side involving the cardinal $\mathcal N$ also fits the structure of the Weyl spectral formula. 
On the GR side of the same story (in the linchpin vacuum energy problem) we encounter another number, $\mathcal N_G$, which has a gravitational entropic interpretation, which can be directly related to the cardinal $\mathcal N$, via an entropic reasoning. Combined with our QFT result this gives us not only the value of the cosmological constant (basically by replacing the cosmological constant $\Lambda$ and the Newton constant $G$ with $\mathcal N$ and the vacuum energy scale $\mu$), but also its perturbative stability. We also get a relation between GR and the renormalization group (RG) on the QFT side in the vanishing G limit and an interpretation of both the Wilsonian scale and the floating RG scales in its universal log part. All this suggests that gravitational entropy (associated with the cosmological horizon) should be interpreted in the IR limit in terms of the cardinal $\mathcal N$ representing the phase space volume associated with a background matter scalar field (providing us with a physical meaning of gravitational entropy), as well as that the gravitational entropy should appear explicitly in the UV definition of the one-loop effective action in the QFT description of that scalar field, that is, that QFT should be defined, using gravity, or gravitational entropy, as a ``universal regulator.'' (It is also tempting to interpret the gravitational entropy of a physical black hole in terms of the cardinal number representing the phase space volume of quantum matter degrees of freedom, that have made the black hole in the first place, and whose QFT description is regulated by gravity.) 

In hindsight, the basic scaling relations derived in~\cite{Freidel:2026wyx} can be simply (and rather naively) understood by saying that the volume of spacetime $L^4$ multiplied by the volume of covariant momentum space, which in turn is the (stable) vacuum energy, or the cosmological constant $\Lambda$  over the Newton constant $G$ (which from Einstein's equations equals dimensionally $1/(L^2 L_p^2)$, implying the seesaw formula for the vacuum energy scale), is the cardinality $\mathcal N$ and thus it scales as the Gibbons Hawking entropy od de Sitter space $L^2/L_p^2$. On the other hand, given the seesaw formula for the vacuum energy, one can say that $L^4 \sim \mathcal N$, and thus $\Lambda \sim 1/L^2 \sim 1/(\sqrt{\mathcal N})$, and also that 
the gravitational entropy $S \sim L^2 \sim \sqrt{\mathcal N} \sim 1/\Lambda$. 
Of course, the non-trivial and the hard part is in establishing the one-loop radiative stability which goes beyond simple dimensional arguments. 
(We also note that in $D$ spacetime dimensions, these simple dimensional arguments give,
for the fixed value of the vacuum energy, $L^D \sim \mathcal N$ and $\Lambda \sim 1/L^2 \sim 1/({\mathcal N}^{2/D})$ as well $S \sim L^{D-2} \sim {\mathcal N}^{(D-2)/D} \sim 1/{\Lambda}^{(D-2)/2}$. 
Also, in Quantum Field Theory in $D$ spacetime dimensions, the vacuum energy scales as the volume of momentum space; in General Relativity, it scales as $\Lambda/G \sim 1/(L^2 L_P^{D-2})$. Thus, the volume of phase space scales as $L^D [1/(L^2 L_P^{D-2})] \sim L^{D-2}/L_P^{D-2}$, which is the correct holographic scaling of gravitational entropy.)

\section{QG=GQ: Modular Spacetime and Metastring Theory}
Suppose one believes in the above treatment of the cosmological constant and hierarchy problems as well as in the expressions for the masses and mixing angles of elementary particles, as expressions of the need for a gravitization of quantumt theory. How does one formulate the QG=GQ dictionary?

Perhaps the simplest central intuition here is based on one could call {\it Quantum Relativity} in analogy with {\it Classical Relativity}:
{In classical relativity we have}: 
{\bf a}) Special relativity --- historically motivated by electromagnetism, but valid universally for all non-gravitational physics --- ({with its fixed Minkowski spacetime/geometry and the crucially new operational view of time, as expressed by the relativity of simultaneity and observed dependent space and time}).
{\bf b}) This gives rise to relativistic field theory in the context of relativistic quantum theory ({where representations of the Lorentz/Poincar{\'e} symmetries lead to the quantum numbers of particles and their antiparticles}). 
{\bf c}) Similarly, special relativity can be ``gravitized'' into general relativity ({endowed with a dynamical classical spacetime}). Then all physics (except for quantum physics?) becomes generally covariant. In this classical relativistic context 
both spacetime and matter are classical.

In the context of what we call Quantum relativity we would like to repeat the same logic~\cite{Freidel:2013zga, Freidel:2014qna, Freidel:2015pka, Freidel:2016pls, Freidel:2017nhg, Freidel:2017xsi, Freidel:2017wst, Freidel:2018apz}:
{\bf A}) and start by the new understanding of the origin of quantum mechanics from the compatibility of the minimal length/time with Lorentz symmetry, which introduces observed dependent spacetimes in superposition, and a maximally symmetric probabilistic description with interfering probabilities governed by the Born rule. ({This new understanding also calls for the concept of modular spacetime, and dual spacetime that does not commute with classical spacetime, as well as the related concepts of Born geometry and relative locality}.) 
{\bf B}) From here we can use the Born geometry to formulate ({the theory of metaparticles, the quanta of metafields, where dual particles, and dual fields, play the role analogous to the discovery of antiparticles in relativistic quantum field theory}). 
{\bf C}) {By gravitizing the above picture, that is, by allowing to curved observed dependent spacetimes in superposition, we gravitize quantum theory} ({by introducing dynamical quantum spacetime}, {dynamical Born geometry, and dynamical and contextual generalizations of the Born rule}, {which turn out to be explicitly realized in the metastring theory}, with metaparticles --- zero modes of the metastring --- providing a new view of dark matter, stemming from dual fields and particles, as well as dark energy, stemming from the geometry of dual spacetime).

Note that from this point of view quantum mechanics and quantum field theory represent what one might call second (quantum) relativity (with matter being treated from the quantum point of view while spacetime stays classical). 
What one might call third relativity (apparently called for by Finkelstein~\cite{Finkelstein:2012Qua} and Wheeler (as quoted by Finkelstein)) would treat both matter and spacetime as quantum concepts.
{In that description one would have inherent dynamical quantum probabilities and inherent dynamical contextuality in a fully background independent quantum theory~\cite{Minic:2003en, Minic:2003nx}}

{In order to discuss quantum relativity we need to introduce modular variables} (as originally discussed by Aharonov and collaborators~\cite{Aharonov:2005uc} --- for a more complete set of references consult~\cite{Freidel:2016pls}): Suppose we define our physics on a lattice (as in, for example, Wilsonian lattice QFT). We may define the continuum limit via a Wilsonian RG. Notice that the lattice (discretized spacetime) is classical and the physics studied on the lattice is quantum.
The first observation is that in quantum theory we need a {\bf lattice ($\IL$) and a dual lattice ($\widetilde{\IL}$)}. To formalize this observation, let us consider,
instead of the standard commutation relations between the position and momentum operators, $[q, p] =i\hbar$,
the commutators of the generators of translations in {\bf phase space}
\begin{equation}
    \hat U_a = e^{\frac{i}{\hbar} \hat p a},\quad
     \hat V_{\frac{2\pi \hbar}{a}} = e^{\frac{i}{\hbar} \hat q \frac{2\pi \hbar}{a}},\quad  \implies
     [\hat U_a, \hat V_{\frac{2\pi \hbar}{a}}] =0.
\end{equation}
This commuting property of the generators of translations in phase space can be also written in terms of {\it modular variables} a la Aharonov et al.,
\begin{equation}
    [\hat q]_a \equiv \hat q\, {\rm mod}\, a\quad
    [\hat p]_\frac{2\pi \hbar}{a} \equiv \hat p\, {\rm mod}\, \frac{2\pi \hbar}{a}\quad \implies
    [[\hat q]_a, [\hat p]_\frac{2\pi \hbar}{a}]=0.
\end{equation}
{We note that, by construction, modular variables are covariant.} (Therefore one can discuss modular energy and modular time as well). Thus, we can 
take the fundamental length $\lambda$ and energy $\epsilon$, so that $\lambda \epsilon \equiv \hbar$.
{Modular variables are non-local, but consistent with classical causality, because of their covariant nature, and this fundamental non-locality could be understood as the origin of the uncertainty principle)}. However, because of their commuting nature, modular variables are consistent with locality as described by covariant quantum fields (viewed as local operators, the uncertainty principle stemming from that operatorial nature).
{Another important feature of modular variables is their contextuality}: {in a double slit experiment the parameters $\lambda$ and $\epsilon$ are {contextual} to
the experiment}. 

Thus~\cite{Minic:2020oho, Hubsch:2024agh, Hubsch:2026lot, Hubsch:2026The}, quantum theory with intrinsic, fundamental probabilities, stems from compatibility of modular spacetime (modular spacetime variables) with fundamental length/time and Lorentz symmetry. Spacetimes ($x$) are thus observer dependent, and are slices of a larger modular spacetime, with classical spacetime ($x$) accompanied by their dual counterparts ($\tilde{x}$) , and the fundamental non-commutativity between the two ($[x, \tilde{x}] = i\lambda^2$), that is defined by the fundamental length/time ($\lambda$). The superposition between observer dependent spacetimes reconciles Lorentz symmetry with the fundamental length/time. This is the origin of the linear nature of quantum theory. However, the superposition of observer dependent spacetimes implies that intrinsic and interfering probabilities are associated with observations (carried out in spacetime), which by the maximally symmetric nature of Lorentz symmetry implies a maximally symmetric probability distribution consistent with equations of motion in spacetime. Thus, the probability distribution has to be Euclidean, or Fisher-like (and Markovian), that is compatible with the symplectic nature of equations of motion, which implies unitary time evolution and the fixed Born rule for the computation of probabilities. The natural measurement basis in this picture is the spacetime basis (or the basis associated with local generators of spacetime symmetries, such as energy and momentum), and the quantum to classical transition involves dual spacetime dynamics. Also, the compatibility of the Lorentz symmetry with fundamental length/time implies the possibility of a local quantum theory (or quantum field theory). Note, that in the case of dynamical spacetimes this understanding of the origins of quantum theory implies a more general ``gravitized'' quantum theory with a dynamical and contextual generalization of the Born rule, endowed with triple and higher order quantum interferences described by hypercubic observables and general intrinsically non-Markovian, history dependent, character of the measurement procedure.
\newline\centerline{---~$\star$~---}

{Let us consider a simple example that illustrates the explicit non-locality of modular variables}~\cite{Aharonov:2005uc}:  Take $H = \frac{p^2}{2m} + V(q)$ and write the Heisenberg equation of motion for $e^{ipR/\hbar}$, or equivalently $[p]_R$~\cite{Aharonov:2005uc},
\begin{equation}
    \frac{\rd [p]_R}{\rd t} \sim \frac{V(q +R/2) - V(q-R/2)}{R},
\end{equation}
where $R$ is some contextuality parameter, such as the distance between two slits in the double slit interference experiment.
The non-locality of this expression is manifest as implied by the ``formula,''
{Quantum mechanics~=~non-locality (from contextual modular variables)~+~causality (compatibility with Lorentz)}.
Now we are ready to reformulate quantum mechanics (QM) using (covariant) modular variables via modular spacetime.

Note that this understanding of the origins of quantum theory tells us something new about quantum spacetime, in the form of modular spacetime, and the non-commutativity between the spacetime and its dual, as defined by the fundamental length/time that is compatible with Lorentz symmetry. 
Let us introduce {modular spacetime} in a more formal manner~\cite{Freidel:2015uug, Freidel:2016pls}:
{\it Formally, modular space is the space of all commuting subalgebras of the Heisenberg-Weyl algebra.}
Note that the familiar canonical commutator $[q, p] =i\hbar$ characterizes the Heiseinberg-Weyl algebra, whereas the zero commutator of modular variables $[[q]_a, [p]_{2 \pi \hbar/a}]=0$ describes a commuting subalgebra of Weyl-Heisenberg.
This formal definition benefits greatly from 
{\bf Mackey's theorem}~\cite{Mackey:1949aa}: {\it The space of all commuting subalgebras of the Heisenberg-Weyl algebra is a self-dual phase space lattice lifted to the Heisenberg-Weyl algebra.}

Thus, covariant modular variables or {modular spacetime} of $d$ spacetime dimensions is endowed with the following structures: 
({\bf1})~A phase space, associated with $x$ and $\tilde{x}$, with a symplectic structure $\mathrm{Sp}(2d)$ captured by the antisymmetric $\omega_{ab}$, and defined by the commutator $[x, \tilde{x}] = i \lambda^2 $. 
({\bf2})~A self-dual lattice on that phase space ($\IL,\widetilde{\IL}$), defining {a doubly-orthogonal} $\mathrm{O}(d,d)$ symmetric 
$\eta_{ab}$ metric.
And finally, 
({\bf3}) to define the vacuum on this self-dual lattice, we need a doubly metric structure, $\mathrm{O}(2,2d{-}2)$, described by another symmetric $H_{ab}$ doubled metric.
{The triple $\omega, \eta, H$ defines what we call {\bf Born geometry} and}~\cite{Freidel:2013zga, Freidel:2014qna, Freidel:2015pka, Freidel:2017xsi}
{their triple intersection gives the Lorentz group --- as demanded by the compatibility }
of {non-locality (captured by the fundamental length/time) that is consistent with classical spacetime causality. (In general we expect dynamical causality and thus a gravitized quantum theory.)}
We also note that according to this understanding of quantum theory, one can be localized in a particular covariant phase space cell, because of the commuting nature of modular variables (and thus local quantum theory, or local quantum field theory is possible), but we can't tell in which cell is one localized because of the fundamental non-commutativity of number operators that move a localized object from cell to cell and the modular variables~\cite{Aharonov:2005uc}. This leads to the uncertainty principle and the non-commutative nature of local quantum (field) operators.

One might ask: how can fundamental length/time be consistent with Lorentz symmetry?
This is possible because of {\it relative (observer dependent) locality}~\cite{Amelino-Camelia:2011hjg, Amelino-Camelia:2011lvm}. Different observers see different spacetimes (slices of modular spacetime).
{So, as already asserted, different spacetimes are in linear superposition, and so fundamental length/time is consistent with Lorentz symmetry.}
Note that this is similar to what happens with spin: the superposition of up and down spin gives the Bloch sphere which is consistent with rotation symmetry, even though spin is discrete.

In this approach the generic quantum polarization~\cite{Freidel:2016pls} is {the modular polarization} (defined via the following discrete Fourier transform), assuming Schr\"{o}dinger's $\psi_n(x)$ 
\begin{equation}
\psi_{\lambda} (x, \tilde{x}) \equiv \sqrt{\lambda} \sum_n e^{-2\pi i n \tilde{x}} \psi_n (\lambda(n+x)),
\end{equation}
(with $x \equiv q/{\lambda}$, $\tilde{x} \equiv p/{\epsilon}$, so $[x, \tilde{x}]=i$, $\lambda \epsilon = \hbar$).
Note, from the point of view of modular polarization, Schr\"{o}dinger's polarization is very singular.
If we introduce $\X^{A}\equiv (x^a , \tilde{x}_a)^{T}$, so that $ [ \widehat{\X}^a, \widehat{\X}^b] = i \omega^{AB}$,
we may write the translations operators in phase space covariantly $W_{\K} \equiv e^{2 \pi i \omega( \K, \X)}$,
where $\K$ stands for the pair $(\tilde{k},k)$ and  $\omega(\K,\K')=k \cdot \tilde{k}' - \tilde{k}\cdot k'$.
(These $W$ variables represent a generalization of {Aharonov-Bohm phases, which are prototypical examples of modular variables}.)

So far we have centered our discussion on the covariant quantum phase space as an example of modular space, but we have mentioned the possibility of a new concept of modular spacetime, and now we are ready to discuss modular spacetime as a precise example of quantum spacetime.
Consider~\cite{Freidel:2018apz} a {\bf metaparticle} (mp) propagating in a modular space defined by Born geometry --- $\omega, \eta, H$. The metaparticle world-line action is
$S_{\rm mp} = \int \rd\tau L_{mp}$ (canonical particle --- $\mu \to 0$ and $\tilde{p} \to 0$) with the metaparticle Lagrangian
\begin{equation}
L_{\rm mp} = p_\mu\, \dot x^\mu +\tilde p^\mu\, \dot{\tilde x}_\mu +\lambda^2 p_\mu\, \dot{\tilde p}^\mu - 
\frac{N}{2}\left(p_\mu p^\mu +\tilde p_\mu \tilde p^\mu - m^2\right) +{\tilde{N}}\left(p_\mu \tilde p^\mu - \mu \right),
\end{equation}
where the central aspects of Born geometry can be found as follows: 
$\omega$ is in (``Berry-phase'') $p_\mu\, \dot{\tilde p}^\mu$, 
$\eta$ in the diffeomorphism constraint $p_\mu \tilde p^\mu = \mu$
and 
$H$ in the Hamiltonian constraint $p_\mu p^\mu +\tilde p_\mu \tilde p^\mu = m^2$.
{Here we have been forced to introduce {\bf dual spacetime}} $\tilde{x}$, $[x, \tilde{x}] = i \lambda^2$, and {\bf dual momentum space} $\tilde{p}$, $[p, \tilde{p}] = 0$.
(Also, $[x, p] = i\hbar = [\tilde{x}, \tilde{p}]$.) {Therefore, spacetime $x$ is fundamentally quantum, and we will later comment on the quantum distinguishable nature of the statistics of these spacetime quanta.}
The metaparticle can be understood also as follows: If one second-quantizes Schr\"{o}dinger's $\psi(x)$ one naturally ends up with a quantum field operator ${\hat{\phi}}(x)$.
Similarly, the second quantization of the modular $\psi_{\lambda} (x, \tilde{x})$ would lead to
a modular quantum field operator ${\hat{\phi}}_{\lambda} (x, \tilde{x})$ ({\bf modular fields} or {\bf metafields})
\be
{\hat{\phi}}(x) \to {\hat{\phi}}_{\lambda} (x, \tilde{x}),
\ee
with $[x, \tilde{x}] = i \lambda^2$ implies that we are dealing with a covariant (and contextual) non-commutative field theory~\cite{Freidel:2017nhg, Freidel:2017wst, Minic:2020oho}.
{Thus, we expect mixing of UV and IR physics, and a double Renormalization Group (RG), of, in general, a cardinal RG nature, and thus, not a usual effective field theory (EFT) description.}
Classical spacetime label $x$ of canonical QFT represent a choice of (classical spacetime) polarization in modular (quantum) spacetime with 
a contextuality parameter $\lambda$.
{Averaging over dual spacetime $\tilde{x}$ implies, generically, a classical evolution from the unitary evolution in the spacetime basis.}

The quanta of canonical quantum fields $\phi(x)$ --- particles (and their antiparticles), and therefore, quanta of modular quantum fields $\phi_{\lambda}(x, \tilde{x})$ --- metaparticles.
(In the condensed matter context we would have quasi-metaparticles~\cite{Barnes:2021akh}.)
Hence: the first prediction of modular spacetime approach to quantum theory is in the existence of metaparticles~\cite{Freidel:2018apz}.
(We will later argue that dual particles, correlated to visible particles, represent dark matter.)
In particular, if we turn on backgrounds $p \to p + \phi$ and $\tilde{p} \to \tilde{p} + \tilde{\phi}$, and so, we naturally have {\it ``dark matter'' fields} {$\tilde{\phi}(x)$} in the effective classical spacetime $x$ description (after integrating over the dual spacetime $\tilde{x}$ --- the procedure related to quantum measurement in this understanding of quantum theory).
{Note that visible $\phi$
and invisible (dark matter) ${\tilde{\phi}}$ do not commute, and given that the visible matter is in the particle basis, $\tilde{\phi}$ describes a field-like, or wave-like, ``macroscopically quantum,'' fuzzy dark matter.}

The effective action for such dual ``particles'' (dual fields), or dark matter quanta (to leading order in $\lambda$) reads as~\cite{Minic:2020oho, Berglund:2020qcu, Berglund:2022qsb, Berglund:2023gur}
\begin{equation}
    S_{\rm eff} = - \int \sqrt{{g(x)}{\tilde{g}(\tilde{x})}} [R(x) + \tilde{R}(\tilde{x})+ 
    L_{\rm m} (A(x, \tilde{x})) + \tL_{\rm dm}   ( \tilde{A}(x, \tilde{x})) ].
\end{equation}
Here the $A$ fields denote the usual Standard Model fields, and the $\tilde{A}$ are their duals, as predicted by the general (modular) formulation of 
quantum theory that is sensitive to the minimal length.
Note that we need to integrate over the dual space coordinates $\tilde{x}$ to get an effective
description of {\bf visible matter, $A(x)$,  and dark matter, $\tilde{A}(x)$}, in classical $x$ spacetime.
{If we include the general dynamical geometry of dual spacetime} (to leading order in $\lambda$) we get a description of dark energy from the classical spacetime point of view:
\begin{equation}
    S_{\rm eff} = - \int \sqrt{-g(x)} \sqrt{-\tilde{g}(\tilde{x})} [R(x) + \tilde{R}(\tilde{x})+...].
\end{equation}
In this leading limit, the $\tilde{x}$-integration in the first term 
defines the gravitational constant $G_N$, and in the second term produces a {\it positive cosmological constant constant}.
{In general we end up with a time-varying {\bf dark energy}~\cite{Hur:2025lqc}}.
{Also, visible and dark matter degrees of freedom are naturally correlated (via the minimal length $\lambda$) which might indicate the origin (from fuzzy dark matter) of the so-caled Milgrom scaling (galaxies, clusters, superclusters) and the associated acceleration} $a_0 \sim c H/(2 \pi)$~\cite{Edmonds:2013hba, Edmonds:2016tio, Edmonds:2017fce, Edmonds:2017zhg,  Edmonds:2020tug, Edmonds:2024qsj}, where $\Lambda \sim H^2$, was calculated in the last section. 

Let us comment on this interesting connection between the fuzzy dark matter sector and the dark energy sector.
Take a fuzzy dark field that is dual to a generic Standard Model field, including a possible axion and its dual,
and consider its vacuum energy. By the arguments presented in Section~\ref{s:PSC+}, on Cardinal Renormalization Group and its relation to General Relativity, that vacuum energy can be stabilized at one loop, and computed to be related to the observed cosmological horizon scale as well as the Planck scale. That vacuum energy will necessarily gravitate and create a gravitational well in a large scale cosmological structure for whose formation the fuzzy dark matter is necessary for. The baryonic matter acts like a probe in this, classically invisible well (as it is a purely quantum effect), and so the observed acceleration can indeed be of the order $a_0 \sim c H/(2 \pi)$~\cite{Edmonds:2013hba, Edmonds:2016tio, Edmonds:2017fce, Edmonds:2017zhg,  Edmonds:2020tug, Edmonds:2024qsj}, where $\Lambda \sim H^2$. That acceleration, perhaps spread around this central value for different structures, would be another macroscopic gravitational/cosmological manifestation of a fundamental quantum effect - vacuum energy, that is also responsible for dark energy.

\subsection{Explicit Realization of QG=GQ in Metastring Theory}

In this subsection we want to present an explicit realization of the gravitized quantum set-up in terms of a chiral phase-space T-duality covariant reformulation of the bosonic string, or what we call the ``{\bf metastring},''~\cite{Freidel:2013zga, Freidel:2014qna, Freidel:2015pka, Freidel:2017xsi}. 
Such a formulation points to the origins of string theory in quantum foundations~\cite{Hubsch:2026qfj}. This viewpoint is also consistent with our intuitions that string theory should be also thought of from the bottom up point of view, where the ``QCD string''
found in the limit of large number of colors~\cite{tHooft:1973alw, Witten:1979kh} (see also~\cite{Karabali:1998yq, Leigh:2006vg, Freidel:2006qy, Freidel:2008pw}), should be naturally extended to the electroweak sector, given the participation of quarks in electro-weak interactions, thus suggesting the existence of a ``Standard Model string'', even when gravity is turned off and decoupled. One then expects that the ``Standard Model string'' can be extended to include the full quantum gravity, seen as gravitized quantum theory, as represented by the metastring formulation.

The following discussion also includes a non-perturbative proposal of metastring theory viewed as an explicit realization of QG=GQ~\cite{Berglund:2022qsb, Berglund:2023gur}, a matrix model-like, time-asymmetric\,(!) identification, $(\pa_{\sigma} \cdot) \equiv [\widehat{\X}, \cdot]$, where the $\widehat{\X}$ matrix comes from the modular world-sheet, with, in general, cubic matrix entries representing the spacetime quanta, on which we will comment at the end of this subsection. The relevant action reads as
\begin{equation}
S^{\text{ch}}_{\text{str}}=
\int
\rd\tau\,\rd\sigma~
    \Big[(\pa_{\tau}{\X}^a) \big(\eta_{ab}(\X)+\omega_{ab}(\X)\big)
    -(\pa_\sigma\X^a)H_{ab}(\X)\Big] (\pa_\sigma\X^b), 
\end{equation}
where $\X^a\equiv (X^a/\lambda ,\tilde X_a/\lambda )^{T}$ 
are coordinates on phase-space like (doubled) target spacetime and $\eta, H,\omega$ are all dynamical. $x^a, \tilde x_a$ come from the left and right moving modes of the bosonic string,
\begin{equation}
    x^a\equiv x^a_L + x^a_R,\quad \Tilde{x}^a \equiv \Tilde{x}^a_L - \Tilde{x}^a_R.
\end{equation}
    In the context of a flat metastring we have 
 constant $\eta_{ab}$,  $H_{ab}$
 and $\omega_{ab}$ (zero $\omega_{ab}$ provides a connection to double field theory~\cite{Siegel:1993th, Siegel:1993xq, Hull:1998vg, Hull:2004in, Hull:2009mi})
\be\label{etaH0} 
	\eta_{ab} = \left( \begin{array}{cc} 0 & \delta \\ \delta^{T}& 0  \end{array} \right),\quad
H_{ab} =  \left( \begin{array}{cc} h & 0 \\ 0 &  h^{-1}  \end{array} \right),
\quad \omega_{ab} = \left( \begin{array}{cc} 0 & \delta \\ -\delta^{T}& 0  \end{array} \right) ,
\ee
The standard Polyakov action~\cite{Polchinski:1998rq} is obtained when setting $\omega_{ab}=0$ and integrating out the $\tilde x_a$ (with $h_{ab}$(X) representing gravity in classical spacetime with zero beta function equations for $h_{ab}$ implying  euclidean Einstein's GR equations)
\begin{equation}
    S_P=\int \sqrt{\gamma}\,\rd\tau\,\rd\sigma~
    \Big(\gamma^{\alpha\beta} (\pa_\alpha X^a)(\pa_\beta X^b) h_{ab}(X)  + \ldots\Big)
\end{equation}

The triplet $(\omega,\eta,H)$ define the Born geometry~\cite{Freidel:2013zga, Freidel:2014qna} and the metastring  propagates in modular, not classical, spacetime. Thus, the string propagates in the geometry of quantum theory, and it makes that geometry dynamical. {\it Thus, the metastring is an example of a gravitized quantum theory!} Note that the symplectic background simply does not exist for the spacetime string. But this background comes about from the usual Kalb-Ramond antisymmetric field background, after a T-duality transformation. Thus, it is generically present, and it does not exist in the canonical presentation, because of the choice of the spacetime basis, which is not generic for string theory.
Recall: the {\it space} of commuting subalgebras of the Heisenberg algebra, $[\hat x,\hat{\tilde{x}}]=i\lambda^2$, 
defines modular spacetime~\cite{Freidel:2015uug, Freidel:2016pls}.
The new feature in the metastring formulation of the bosonic string is intrinsic non-commutativity 
and so there is a new  Heisenberg algebra (the standard vertex operators now appear as representations of a Weyl-Heisenberg algebra, and there are no cocycles in this formulation)
\begin{equation}
    [\X^a,\X^b]=  i l_s^2 \omega^{ab} \implies [X^a,\Tilde{X}^b]=i\delta^{ab} l_s^2.
\end{equation}
Intuitively, for a non-local, string-like probe 
\begin{equation}
\delta q \sim G_N \delta p \to \delta q \sim G_N \delta{\tilde{p}} \sim G_N \frac{1}{\delta{\tilde{q}}} \to \delta q \delta{\tilde{q}} \sim G_N \to [q, \tilde{q}] \sim i \ell_P^2,
\end{equation}
as well as the standard commutators (with $[\Pi, \tilde{\Pi}]=0$)
\begin{equation}
    [\X^a,\Q_b]=  i \hbar \delta^a_b \implies [X^a,\Pi_b]=i\delta^a_b\hbar,\quad 
    [\Tilde{X}^a,\Tilde{\Pi}_b]=i\delta^a_b\hbar.
\end{equation}
Note, if Kalb-Ramond background $B_{ab}$ (stringy ``axion'') is constant, but non-zero, dual coordinates do not commute! In general we have non-associativity~\cite{Freidel:2017wst} [and a possible connection to the origin of the Standard Model (SM), as pointed a long time ago by G\"unaydin and G\"ursey~\cite{Gunaydin:1973rs, Gunaydin:1974fb}].
{The zero modes of the metastring are metaparticles}~\cite{Freidel:2018apz} and they look like little rigid strings. (So, as already stated, each Standard Model particle has a correlated ``dual'' --- dark matter phenomenology~\cite{Berglund:2020qcu, Berglund:2022qsb, Berglund:2023gur}.

The metastring propagates in a modular spacetime background, but how could we ``see'' modular spacetime?
Given what is said in the above, one way would be to, entwine particles, instead of scattering them.
Vertex operators $V_K$ describe plane waves as asymptotic particle states, and in the standard treatment they have co-cycles in the Polyakov string if we
assume that $[x, \tilde{x}] =0$
\be
V_{\Q}\,V_{\Q'} = e^{i (p \tilde{p'} - \tilde{p} p')}V_{\Q'}\,V_{\Q}.
\ee
However, as already pointed out, the cocycle factor $e^{i (p \tilde{p'} - \tilde{p} p')}$ indicates the fundamental non-commutativity
of $x$ and $\tilde{x}$.
Can this entwining of particles be measured?
(Essentially we are talking about the ``R-matrix,'' in the sense of ``swapping of particles,'' 
instead of
the S-matrix --- ``scattering of particles.'')
Note that the standard 2d reduction of the degrees of freedom in string theory (implied by its high temperature behavior), is consistent with the universal ``asymptotic silence of quantum gravity'' and it could be explored by looking at emergent planarity of generic 4-jets at the LHC; 
this is indeed currently being discussed 
by Nina Ilic, Dejan Stojkovic, DM et al.~\cite{Anchordoqui:2010er, Berglund:2022kew}.
    
As already stressed, the metastring has {a dynamical Born geometry}, $\omega_{ab}(\X),\eta_{ab}(\X), H_{ab}(\X)$, 
but Born geometry is the geometry of the modular spacetime formulation
of quantum theory. 
Thus, {by making Born geometry dynamical we can naturally ``gravitize quantum theory''} --- that is, make the geometry
of quantum theory dynamical. 
Also, metastring is a theory of quantum gravity, and so we arrive at ``QG = gravitized quantum theory,'' with experimental implications associated with triple and higher order interference, which from this point of view represent ``smoking gun'' evidence for metastring theory. Note that metastring is an example of a relativistic quantum gravity, with a natural non-relativistic limit described by the effective Nambu dynamics of cubes and hypercube observables. We will comment about this important point at the end of this section.
This reasoning is ``top-down'' and it complements the ``bottom-up'' reasoning presented in the beginning of this lecture. 
(So, in a similar vein to how classical GR gravitizes all of classical physics, the metastring theory represent a gravitization of quantum physics, which in turn defines what we mean by ``quantum'' in quantum gravity.)

It is possible to understand the concept of gravitization of quantum theory from the following picture. Consider particle interactions as $0{+}1$ quantum gravity.
As is well known, quantum field theory can be understood as $0{+}1$ quantum gravity/cosmology.
For example: consider the $g \phi^3$ theory. It's classical equations are
\be
(\partial^2 + m^2) \phi + g \phi^2 =0.
\ee
From the $0{+}1$ quantum gravitational viewpoint $\phi$ represents the wave-function of $0{+}1$ universes, and the above equation can be understood as non-linear Wheeler-DeWitt equation (in a particular gauge).
The interaction vertex is associated with {topology change}.
From the point of view of classical spacetime background this equation describes a decay of a particle (captured by the Born rule or the S-matrix).
From a QG=GQ viewpoint of $0{+}1$ universes (particles) the interaction vertex represents a fundamental triple correlation associated with triple interference of $0{+}1$ dimensional universes.
In the case of gravitons we would have $n$-correlations; $n = 3,4,5\dots$, where what we call the classical spacetime hides higher order quantum correlations of $0{+}1$ dimensional universes.
The same picture can be generalized for the pants diagram for strings. Thus, the fundamental vertex of string field theory represents intrinsic triple interference.

Finally, we need to address the question of statistics of the metastring, and its fundamental ``quantum spacetime'' constituents: Unlike matter, which is granular and cuttable --- consisting of ({\em anti-commutative, indistinguishable}) fermionic quanta that are held together through interactions that are mediated by ({\em commutative, indistinguishable}) bosonic quanta (as encapsulated in the spin-statistics theorem of local QFT) --- spacetime constituents are of a fundamentally different nature.
Thus, in order to extend this atomic picture to spacetime we have to take into account the fundamental difference between spacetime and matter:
spacetime is extended and non-cuttable, except at spacetime singularities where the concept of spacetime breaks down. 

The claim here is that {spacetime quanta obey} {\bf infinite statistics}, that is 
{\it quantum-distinguishable, or quantum Boltzmann statistics, 
$a_i {a_j^{\dagger}} = \delta_{ij}$} defining a Cuntz or free algebra, and being implied by the fundamental non-commutativity of the metastring, and the associated non-commutative probability theory applicable to matrix models~\cite{Gopakumar:1994iq}. These spacetime ``atoms'' are {held together by higher order quantum correlations responsible for higher order interference effects inherent to the metastring description, even in its matrix model-like form, to be discussed in what follows.}
(One could associate the spacetime Avogadro number to the cardinal number $N \sim 10^{31}$ that appears in the 
vacuum energy formula $\delta \sim \sqrt{l\,\ell_P}$.)
Such unique statistical properties of spacetime quantum could be explored in the gravitational Brownian motion via gravitational interferometry, where the similar relation $\delta \sim \sqrt{l_{GI}\,\ell_P}$ appears, with $l_{GI}$ being the characteristic length associated with the gravitational interferometer (GI)~\cite{Verlinde:2019ade, Verlinde:2019xfb}.

Finally, we comment on the non-perturbative formulation of the metastring and its relation to the Nambu dynamics and the cubic and hypercubic observables associated with triple and higher order quantum interference phenomena that represent the ``smoking gun'' of the QG=GQ dictionary. By making the world sheet a modular space (and thus naively, doubling it) and by Fourier transforming dual world-sheet coordinates, we end up with a {\bf matrix model} realization of the metastring action
\be
S_{\text{meta}}=
\int
\rd\tau \rd\sigma~
    \Big[(\pa_{\tau}{\hat{\X}}^a) \big(\eta_{ab}(\hat{\X})+\omega_{ab}(\hat{\X})\big)
    -(\pa_\sigma\hat{\X}^a)H_{ab}(\hat{\X})\Big] (\pa_\sigma\hat{\X}^b).
\ee
Also after using the dictionary for matrices $\pa_\sigma \cdot \equiv [\widehat{\X}, \cdot]$, we obtain the following matrix model in one extra dimension ($26{+}1$ for the bosonic string)
\be
S^{\text{M}}_{\text{GQ}}=
\int
\Big( (\pa_\tau \hat{\X}^i) [\hat{\X}^j, \hat{\X^k}] 
  t'_{ijk}(\hat{\X})
  -[\hat{\X}^i, \hat{\X}^j] [\hat{\X}^k, \hat{\X}^l]
   h_{ijkl}(\hat{\X})\Big).
 \label{e:t'}
\ee
Here the ``triple'' $t'_{ijk}$ background combines the symplectic form and the bi-orthogonal metric of Born geometry.
(Owing to contraction with the pair of identical commutators, the quartic background evidently must satisfy $h_{ijkl}=-h_{jikl}=-h_{ijlk}=+h_{klij}$.)
Another thing one should realize is that at strong coupling the string thickens into a membrane (the string coupling being the size of that thickness). So, one naturally ends up with matrix {\em\/cubes\/}! Remembering that the Nambu bracket of three objects
$A, B, C$ is 
\be
[A,B,C] \equiv (\pa A)[B,C] + (\pa B)[C,A] + (\pa C)[A,B],
\ee
we obtain the final, ``cubic,'' form of the non-perturbative metastring (where $\X_c$ denotes the cubic generalization of 
square matrices~\cite{Hubsch:2026qfj}) 
\begin{equation}
S^{\text{MM}}_{\text{GQ}}=
\int
\Big( [\hat\X_c^i, \hat\X_c^j, \hat\X_c^k] t_{ijk}(\hat\X_c)
    -[\hat\X_c^i, \hat\X_c^j] [\hat\X_c^k, \hat\X_c^l] h_{ijkl}(\hat\X_c)\Big),
\end{equation}
where $t'_{ijk}$ from~\eqref{e:t'} is restricted to the totally antisymmetric $t_{ijk}$. The symplectic form $\omega_{ab}$ and the bi-orthogonal metric $\eta_{ab}$ can be found once the totally antisymmetric $t_{ijk}$ background is reduced to the $t'_{ijk}$ background. We note the appearance of two natural Hamiltonians in this {\bf cubic matrix model}, which suggests the importance of Nambu's dynamics~\cite{Hubsch:2026qfj}.

Note that the metric $H_{ij}$ is going to satisfy an Einstein-like equation sourced by $t_{ijk}$.
The corresponding geodesic equation implied by Einstein's equations will be of the general form~\cite{Hubsch:2026qfj}
\be
\frac{\rd\phi^i}{\rd s} + \Gamma^i_{jk}\frac{\rd\phi^j}{\rd s} \frac{\rd\phi^k}{\rd s} = t^{ijk}\, \phi_j \phi_k,
\ee
where $s$ is the appropriate evolution affine parameter associated with the line element of the geometry that solves Einstein's equations in the limit of classical spacetime.
This geodesic equation should be compared to
the so-called Nambu quantum theory~\cite{Minic:2002pd, Minic:2020zjb, Bhatta:2023biy}
\be
\frac{\rd\psi_a}{\rd\tau} = \Gamma_{abc}\, \psi_b \psi_c,
\label{e:EdeformDpsi}
\ee
where $\tau$ is the appropriate evolution parameter, which carries the same information (in the energy eigenbasis as the Nambu equation for the density cube, if we think of $\psi$ as being associated with ``pure states''). In the context of the canonical quantum theory Sch\"odinger's equation is the geodesic equation on the manifold of pure states, and it implies the von~Neumann equation for the density matrix for pure states. (Note also, that in the context of non-linear optics an effective triple interference phenomenon can be observed, using equations of the above form, by replacing $\psi$ with components of the electric field~\cite{Namdar:2021czo}.)
Thus, in the context of the proposed non-perturbative formulation of the metastring one should, in the cubic matrix picture, have a covariant analog of the Nambu equation for the density cube~\cite{Hubsch:2026qfj}
\begin{equation}
\dfrac{\rd}{\rd s}\,\hat\rho_c = i[\hat\rho_c,\hat{H}_1,\hat{H}_2]\;.
\label{NambuQM-cube}
\end{equation}
Here the covariant time is defined as
\begin{equation}
\rd s^2 \define \Tr h_{ij}(\X_c) \rd\X_c^i \rd\X_c^j,
\end{equation}
and the two Hamiltonians needed for Nambu's dynamics descend from the metastring Hamiltonian
$\partial_{\sigma} \X^A \partial_{\sigma} \X^B H_{AB}$, as well as the generator of dilatations, and in the matrix form read as
\begin{equation}
\hat{H}_1 \define [\hat{\X}_c^i, \hat{\X}_c^j] [\hat{\X}_c^k, \hat{\X}_c^l] h_{ik} (\hat{\X}_c) h_{jl}(\hat{\X}_c),
\end{equation}
(with $h_{ijkl}(\X_c) = h_{ik}(\X_c) h_{jl}(\X_c)$)
as well as
\begin{equation}
\hat{H}_2 \define [\hat{\X}_c^i, \hat{\X}_c^j, \hat{\X}_c^k] t_{ijk}(\hat \X_c),
\end{equation}
where $h_{ij}(\X_c)$ is determined by the solutions of the ``cubic matrix'' Einstein equation for $h_{ik}(\X)$, implied by the analog of the requirement of conformal invariance for metastring theory, and similarly for $t_{ijk} (\X_c)$.
These are the Hamiltonians in the interaction picture and $\rd s$ is the ``proper time'' in this Tomonaga--Schwinger version of Nambu's defining equation for the density cube. Note that the intrinsic non-commutativity of the metastring 
$[\hat\X^a, \hat\X^B] = i 
\omega^{AB}$
would have to be generalized 
in the non-perturbative formulation to~\cite{Hubsch:2026qfj}
\be
[\hat\X_c^i, \hat\X_c^j, \hat\X_c^k] = i t^{ijk} ( \hat \X_c),
\ee
with $t_{ijk}(\X_c)$ satisfying the equations of motion implied by the analog of the requirement of conformal invariance for metastring theory. 

Here by the analog of the requirement of conformal invariance, in the context of a matrix model formulation, we could require the vanishing of the beta function of the matrix analog of the Renormalization Group (RG) equations~\cite{Brezin:1992yc} (in the Cardinal RG form). Even the defining Nambu equation for the density cube would have to be determined to be consistent with the geodesic equations for the quantum modular spacetime geometry of metastring theory. Also, integration of dual spacetime would provide a natural mechanism for the emergence of canonical quantum theory and its appropriate classical limit. We remark that the above Hamiltonians $H_1$ and $H_2$ represent both the pure open string sector as well as the coupling between the closed string (gravity) and open string sectors, which is physically appropriate for experiments involving massive quantum probes in which we claim new phenomena of intrinsic triple and higher order interference appear~\cite{Berglund:2023vrm}.

Indeed, if the $t^{ijk}$ background is given by $t^{ijk} = \epsilon^{ijkl} \X^l$ {(where we have reduced the span of $i,j,k,l$ to four dimensions)},
then we would end up with the ternary Nambu--Lie algebra considered in~\cite{Bhatta:2023biy} which, as reviewed above, combined with the equations of Nambu dynamics, implies the phenomenon of intrinsic triple interference!
Thus, the most important point is that the ``smoking gun'' for a non-perturbative formulation of string theory as gravitized quantum theory, as proposed in this work, could be found in intrinsic triple interference of massive quantum probes at low energy~\cite{Berglund:2023vrm}. In our previous work~\cite{Berglund:2023vrm, Hubsch:2024agh, Hubsch:2026lot} we have presented arguments regarding the scale of such low energy effects, to wit, the observed scale of vacuum (dark) energy, dynamically associated (from the metastring point of view) with the geometry of dual spacetime, which also plays role in the emergence of classical physics from its underlying quantum description, as is relevant for massive quantum probes, such as the proposed experiment involving falling nanoparticles and the non-linear Talbot effect~\cite{Berglund:2023vrm}.

We also note that the density cube can be related to the S-cube, in complete analogy with the formal relation between
the density matrix and the S-matrix~\cite{Hagston:1980xe}. This justifies the statement that non-perturbative string theory involves observables other than canonical S-matrices. Also, the closed string sector has an infinite number of interactions, which correspond to higher order interference phenomena, that can be all built, in principle, from the fundamental ``cubic interaction'' represented by the Nambu triple bracket. This procedure illustrates the claim that in the context of quantum gravity one needs new observables and new measurement procedures, and also why one Hamiltonian ($H_1$) could be taken in the canonical sense and the other Hamiltonian ($H_2$) as a suitably defined ``gravitational deformation'' of the original Hamiltonian of the system and why this procedure should be generalized to all orders for hypercubic observables and higher order back-reaction in quantum gravitational measurement.

Note that the cubic discretization of the membrane world volume might ultimately have something to do with the ``membrane-like'' $2{+}1$ dimensional nature of the general, background independent, ``holographic'' boundaries of the observed $3{+}1$ dimensional spacetime, but that is an open question. The more interesting aspect is that the theory lives in a quantum spacetime, and that it has the structure of a gravitized quantum theory that is endowed with observables more general than the canonical S-matrix observables. The theory should also produce quantum measures different from the canonical Born measure, and thus the problem of measures on the space of string compactifications should be revisited from this new point of view. The theory does contain the Nambu bracket needed for the covariant formulation of M(atrix)/M-theory, and even though the theory is bosonic, given the fact that all superstring theories (different limits of M-theory) emerge from the bosonic string~\cite{Casher:1985ra}, a covariant formulation of M-theory should descend from this cubic matrix model formulation.
Given the fact that T-duality is naturally incorporated in the metastring formulation, this particular shortcoming of the M(atrix) model formulation should be remedied as well. 
(The T-dual partner of M-theory is F-theory~\cite{Polchinski:1998rr}, whereby the above proposal naturally implies the appearance of hypercubical (rank-4) matrices. In fact, this might already be implied by the $h_{ijkl}(\hat{\X}_c)$ background in the above expression for $S^{\text{MM}}_{\text{GQ}}$, its $2{+}2$ split index structure indicative of the modular worldsheet as well as of the auxiliary torus needed for the geometric implementation of the $SL(2;\mathbb{Z})$ S-duality of the IIB-string.) In that context one could encounter the following matrix model that involves hypercubic (hc) (''$2{+}2$-dimensional spacetime'') matrices
\begin{equation}\label{e:MMGQaction}
\begin{aligned}
{\hat{S}}^{\text{MM}}_{\text{GQ}}
&= [\hat\X_{hc}^I, \hat\X_{hc}^J, \hat\X_{hc}^K, \hat\X_{hc}^L] s_{IJKL}(\hat\X_{hc})
 \\
&\qquad
 -[\hat\X_{hc}^I, \hat\X_{hc}^J] [\hat\X_{hc}^K, \hat\X_{hc}^L]
 h'_{IJKL}(\hat\X_{hc}) + [\hat\X_{hc}^A, \hat\X_{hc}^B] [\hat\X_{hc}^C, \hat\X_{hc}^D] g_{ABCD}(\hat\X_{hc}),
\end{aligned}
\end{equation}
where $h'_{IJKL}$ derives from the doubled metric of the metastring and $g_{ABCD}$ from its bi-orthogonal counterpart, needed to capture covariant T-duality, and their relative negative sign follows from the chiral phase-space nature of the metastring. The symplectic form of the metastring is absorbed in the totally antisymmetric
$s_{IJKL}$ background. In~\eqref{e:MMGQaction}, the indices $A,B,C,D,I,J,K,L,$ label $26{+}2$ dimensions (including the soldering of internal and external ``toroidal, +2'' indices) and where background independence is 
buried in the Cardinal Renormalization Group, associated with the phase-space character of the metastring, which is also characteristic of the above matrix models.
There are now three natural Hamiltonians $H_1, H_2, H_3)$ associated with $s_{IJKL}$, $h'_{IJKL}$ and $g_{IJKL}$ respectively, which can be used to define the dynamical evolution via the quantum Nambu equation for hypercubic density matrices
\begin{equation}
\dfrac{\rd}{\rd s}\,\hat\rho_{hc} = i[\hat\rho_{hc},\hat{H}_1,\hat{H}_2, \hat{H}_3]\;.
\label{NambuQM-tesseract}
\end{equation}
Such a {\bf hypercubic matrix model} would incorporate both T-duality as well as S-duality (in the overarching bosonic formulation), as well as some U-duality combination that does not reduce to either T- or S-duality~\cite{Polchinski:1998rr}.
The cubic and hypercubic matrix models should be naturally related in the spirit of the relation between M theory and F theory~\cite{Polchinski:1998rr}. The $2{+}1$ dimensional character of the M-theory cubic matrix model should emerge from the $2{+}2$ dimensional nature of the F-theory hypercubic matrix model, in the limit of a vanishing torus. 
Also, in a possible, but not generic, emerging supersymmetric limit, these cubic and hypercubic matrix models which make the geometry of quantum theory dynamical and unified, and implement the cubic and hypercubic observables of a gravitized quantum theory, with a dynamical and contextual Born rule implying triple and higher order quantum interference, should reduce to the well-known matrix models for IIA string/M-theory~\cite{Banks:1996vh} and the IIB string~\cite{Ishibashi:1996xs}, albeit in a covariant and duality-symmetric form. Similarly, given the origin of the heterotic string from the bosonic string, and the duality between the heterotic and the type I string~\cite{Polchinski:1998rr}, the above matrix models can be used for their non-perturbative covariant and duality-symmetric definition in an emergent supersymmetric limit.

In principle, this cubic matrix version of the metastring contains all the features discussed in this talk. It is a theory of a dynamical (gravitized) geometry of quantum theory, with high-order interferences, with a dynamical Born rule, relative/observer-dependent locality, as well as with gravitational equations for quantum spacetime emerging (as they do in canonical string theory) from the fixed point of a double RG (of the Cardinal Renormalization type) which would control the dynamics (as a geodesic equation on quantum spacetime) of that gravitized quantum theory. The theory has both spacetime and its dual, and thus the features required for addressing the question of quantum measurement, as well as the physics of the dual spacetime associated with dark matter and dark energy. The theory lives in modular spacetime and thus has the features needed for the correct evaluation of the vacuum energy as well as the parameters of the visible matter sector. As it is rooted in bosonic string theory in some limit it has the required visible degrees of freedom (without the requirement of supersymmetry, which is only an emergent feature, required for the stability of Minkowski spacetime patches). It may also contain the Standard Model degrees of freedom, after the reinterpretation of the usual $E_8$ theory (that arises in the heterotic string with chiral fermions, from the bosonic string reduced on a 16 dimensional lattice), as an octo-octonionic geometry with a real reduction to the real-octonionic geometry of the unique octonionic quantum theory, whose $SO(9)$ quantum phase does lead to the Standard Model group when combined with the Poincar{\'e} group in 4 spacetime dimensions (as pointed out by G\"unaydin and G\"ursey~\cite{Gunaydin:1973rs, Gunaydin:1973rs}). It also has the potential to describe the dual (invisible) sector. However, it is conceptually a radically new formulation of quantum gravity. Is this non-perturbative proposal for the metastring formulation of a gravitized quantum theory of quantum spacetime and matter relevant for the description of the observed world (in its domain of validity, as other fundamental theories in physics) or not? Only a critical ``smoking gun'' experiment can even begin to answer this question.
That is why searches for intrinsic triple interference with massive quantum probes~\cite{Berglund:2023vrm} are of paramount importance.

\section{Conclusion}

In this lecture we have offered a new view on quantum gravity via the following dictionary
Quantum gravity (QG) = Gravitization of quantum theory (GQ)
where by 
{gravitization of quantum theory we understand a quantum theory with a dynamical geometry (or a dynamical and contextual Born geometry)}.
By combining the classical, non-probabilistic, but background independent, generally covariant character of spacetime physics and the fundamentally probabilistic and contextual nature of quantum physics, characterized with the fixed Born rule, that violates the spirit of the principle of general covariance we claimed in this lecture that {quantum gravity is ``gravitized quantum theory'' (which also sheds light on the origin of quantum theory)} and which is endowed with
{a dynamical and contextual Born rule (and thus, dynamical statistical causality) as well as intrinsic triple and higher order quantum interference, characterized by new cubic and hypercubic observables that take into account quantum correlations between prepared states, what is measured and back-reacted prepared states}. From this point of view a consistent, coherent, comprehensive and cohesive union of quantum theory and general relativity 
(currently only implied by the observations of the cosmological constant and the masses and interactions of elementary particles), 
makes the state-space geometry and its intrinsic probability, dynamical and contextual, with 
experimental tests of higher order interference of massive quantum probes around the corner.
In principle, we have not only triple but quartic, quintic, and all higher order interferences.

Some of the highlights of this point of view is that there is a new concept of quantum spacetime defined by modular spacetime (geometry of quantum theory) variables, which imply the existence of a dual spacetime which does not commute with the canonical spacetime variables (and which should be important for illuminating the quantum measurement puzzle).
There are various consequences of this approach: For example,
fundamental particles (of visible matter) are singular limits
of metaparticles --- correlated particles and dual (dark) particles.
Quantum fields have dual counterparts, quantum fields and dual (dark) quantum fields do not commute (fuzzy dark matter).
Also, dark energy is represented by the curvature of dual spacetime.
Finally,
metaparticles represent zero modes of the metastring (a non-commutative string in a dynamical geometry of modular spacetime) (which represent an explicit realization of the QG=GQ dictionary). Thus, string theory is fundamentally related to the origins of quantum theory and its foundations~\cite{Hubsch:2026qfj}.

Here are some phenomenological implications of QG=GQ intended for future work:
\begin{itemize}[itemsep=-2pt, topsep=-2pt]
\item We have presented the cosmological constant (CC) as a guiding empirical quantum gravity (QG) phenomenon, apart from the parameters of elementary particles. It would be interesting to understand the relevance of our treatment of the cosmological constant problem for gravitational interferometry and searches for QG Brownian motion and the relevance of the statistics of spacetime ``atoms.'' The approach of cardinal regularization and renormalization developed in order to prove the radiative stability of our treatment of the cosmological constant and hierarchy problems should be applied to observable phenomena in particle physics. 
\item One of the robust prediction of our approach is the concept of metaparticles (zero modes of the metastring) which we have argued is relevant for the problem of dark matter such as ``macroscopically quantum'' or fuzzy dark matter. It would be interesting to find ``smoking gun'' signals (if such exist) of this understanding of dark matter.
\item Dark energy appears, to leading order in the fundamental non-commutativity between classical spacetime and dual spacetime, as the curvature of dual spacetime which include the possibility of variable dark energy (DESI). It would be interesting to understand this in more detail and relate to ongoing cosmological observations.
\item It would interesting to understand the relevance of the cardinal number $N$ ($N \sim l^2/\ell_P^2$) for black holes (including, perhaps, the quantum chaotic dynamics near the black hole horizon and ``gravitational wave echoes'').
\item The crucial search for triple (and higher order) quantum interference involving massive quantum probes is the centerpiece of ``gravitized quantum theory.'' It would be interesting to understand a variety of probes of triple interference, ranging from table top to particles physics and cosmological probes.
\item One of the most intriguing results we have presented is contained in various ``see=saw'' formulae for the cosmological constant, the Higgs mass and Standard Model fermion masses and mixing, including the prediction for the neutrino masses and the possible relation between the neutrino and dark energy sectors. ({We have presented bounds on the values of the Standard Model parameters that might be saturated by a Cosmological Attractor mechanism. If so, what would be observational signals of such an attractor mechanism.})
\end{itemize}

\acknowledgments
We thank  P.~Berglund, N.~Bhatta, L.~Freidel, A.~Geraci, J.~Kowalski-Glikman, D.~Mattingly, and T.~Takeuchi for
discussions. 
TH is grateful to the Department of Physics, University of Maryland, and the Physics Department of the University of Novi Sad, Serbia, for recurring hospitality and resources.
DM thanks  Perimeter  Institute  for  hospitality. 
DM is supported in part by the U.S. Department of Energy under contract DE-SC0020262.
This work contributes to the European Union COST Action CA23130 {\it ``Bridging high and low energies in search of quantum gravity (BridgeQG)''}. DM thanks the organizers of the 2$^{nd}$ BridgeQG Training School (held in Belgrade, Serbia, June 2026)
for the invitation as well as its participants for interesting questions and discussions. DM also thanks the organizers of the Rob Leigh Memorial workshop at Perimeter Institute (August, 2026) for the invitation to present this work in loving memory of Rob Leigh, a unique and truly remarkable physicist, a very dear friend and a close collaborator over so many years, who has contributed so much to our lives and to the work presented in this lecture, and who will be tremendously missed. 

\providecommand{\href}[2]{#2}\begingroup\raggedright\endgroup

\end{document}